\documentclass[reprint,aps,prd,nofootinbib,twocolumn,superscriptaddress,preprintnumbers,floatfix]{revtex4-2}

\usepackage{amsmath,amssymb,mathrsfs,amsfonts,amsthm}
\usepackage{physics,bm,cancel,booktabs,extarrows,ulem}
\usepackage{aas_macros,graphicx,orcidlink}
\usepackage[T1]{fontenc}
\usepackage[dvipsnames]{xcolor}
\usepackage{times}
\hypersetup{hidelinks}

\begin{document}

\title{Reconnection-Driven Penrose Process in Kerr Magnetospheres: \\High-Magnetization Limit and Maximum Power}

\author{Qian Wan}
\affiliation{School of Physics and Optoelectronics, South China University of Technology, Guangzhou 510641, P. R. China}

\author{Yehui Hou}
\email{contact: yehuihou@sjtu.edu.cn}
\affiliation{Tsung-Dao Lee Institute, Shanghai Jiao-Tong University, Shanghai 201210, P. R. China}

\author{Peng-Cheng Li}
\email{contact: pchli2021@scut.edu.cn}
\affiliation{School of Physics and Optoelectronics, South China University of Technology, Guangzhou 510641, P. R. China}

\author{Bin Chen}
\affiliation{Department of Physics, School of Physical Science and Technology, Ningbo University, Ningbo, Zhejiang, 315211, P. R. China}
\affiliation{Center for High Energy Physics, Peking University, No.5 Yiheyuan Rd, Beijing, 100871, P. R. China}

\begin{abstract}
Magnetic reconnection in the ergoregion of a rotating black hole can realize the Penrose process by producing negative-energy plasmoids. To determine how the upstream plasma supply regulates this mechanism, we couple global, stationary general-relativistic magnetohydrodynamic inflows with a local relativistic fast-reconnection model. In the high-magnetization limit, we derive a closed-form analytic inflow solution that factorizes the limiting upstream structure from the mass-loading parameter $j_m$, yielding an inverse-loading scaling for the horizon magnetization, $\sigma_H \propto |j_m|^{-1}$. Without calibration to numerical data, this analytic background leads to a semi-analytic model that accurately reproduces the finite-magnetization onset thresholds, peak reconnection powers (within $\sim 4\%$), optimal horizon magnetizations (within $\sim 7\%$), and asymptotic scaling. For radial magnetic surfaces in Kerr spacetime, we find a sharp contrast between local and global energetics: whereas the local extraction efficiency rises monotonically and saturates with magnetization, the integrated negative-energy power peaks at an intermediate horizon magnetization---about four to five times the onset threshold---before decaying as $\sigma_H^{-1/2}$ due to plasma depletion. For a rapidly spinning black hole ($a=0.99$) with a near-equatorial reconnection layer, the peak power reaches $\approx 52\%$ of the split-monopole Blandford--Znajek power at fixed horizon magnetic flux. Moreover, the power-maximizing magnetization can lie below the ballistic-escape threshold for the positive-energy ejecta, separating peak negative-energy production from efficient outward energy transport. These results establish plasma mass loading as a primary regulator of the reconnection-driven Penrose process and provide quantitative benchmarks for dynamical investigations.
\end{abstract}

\maketitle

\section{Introduction}

Accreting rotating black holes power some of the most energetic and rapidly variable phenomena in high-energy astrophysics, including relativistic jets, gamma-ray bursts, and horizon-scale flares \cite{Doeleman:2012zc,Abramowicz:2011xu,Blandford:2022ewb}. Explaining how black-hole rotational energy is tapped and transferred to matter and electromagnetic (EM) fields remains a central problem in relativistic astrophysics. A fundamental mechanism is the Penrose process, whereby rotational energy is extracted through the absorption of negative-energy states within the ergoregion \cite{Penrose:1971uk}. Although the original mechanical process is severely constrained by relativistic velocity thresholds \cite{Bardeen:1972fi,Wald:1974kya,Kovetz:1975cju}, collisional and magnetic extensions circumvent this barrier \cite{Lasota:2013kia,Schnittman:2014zsa,Leiderschneider:2015kwa,Schnittman:2018ccg,Tursunov:2020juz,Rueda:2024xeb,Ruffini:2024irc}. In particular, relativistic magnetic reconnection converts stored magnetic energy into relativistic bulk outflows, plasma heating, and nonthermal particles via plasmoid-dominated dissipation \cite{Priest1986,Lyubarsky:2005zt,Uzdensky:2010,Sironi:2014jfa,Liu:2016sqd,Sironi:2022hnw,French:2022zfv,Comisso:2023ygd,Sironi:2025kgn}. Under favorable conditions, reconnection drives oppositely directed exhausts; when one acquires negative Killing energy inside the ergoregion, its positive-energy counterpart can extract net rotational energy from the black hole.

Building on analytic formulations \cite{Koide:2008xr,Comisso:2020ykg}, extensive work has explored the reconnection-driven Penrose process in the plunging region, across varying magnetic-field orientations \cite{Chen:2024ggq,Shen:2024sdr}, and in diverse black-hole spacetimes \cite{Wang:2025pqh,Cheng:2025qlc,YuChih:2025hsg,Zhao:2025uuk,Wang:2026hez,Yao:2026cvs,Wen-Qi:2026olw,Eshtursunov:2026ueg,Wang:2026ltm,Deng:2026cac,Xu:2026rqr,Jaguri:2026gis}. Meanwhile, general-relativistic magnetohydrodynamic (GRMHD) and general-relativistic particle-in-cell (GRPIC) simulations have revealed current-sheet formation, plasmoid chains, and magnetic-flux eruptions in dynamical magnetospheres \cite{Parfrey:2018dnc,Ripperda:2020bpz,Bransgrove:2021heo,Ripperda:2021zpn,ElMellah:2021tjo,Galishnikova:2022mjg,Dhruv:2024igk}, directly identifying negative-energy plasma populations around Kerr black holes \cite{Meringolo:2025bdu}. Unlike idealized local models that treat upstream flow parameters independently, these dynamical environments tightly couple reconnection to the surrounding magnetosphere. Recognizing this coupling, recent studies have examined reconnection in self-consistent magnetized equilibrium tori \cite{Camilloni:2024tny} and demonstrated the sensitivity of negative-energy production to magnetospheric drift and plasma thermal inertia \cite{BenAchour:2026oqt,Mitra:2026therm}.

Despite this progress, how the magnetization---or equivalently, the plasma mass loading---of a global GRMHD inflow regulates the reconnection-driven Penrose process remains largely unexplored. In a companion study \cite{Wan:2026aio}, we established a covariant geometric criterion for negative-Killing-energy accessibility and defined an EM ergoregion outside which field-guided ejecta cannot access negative-energy states even in the ultrarelativistic limit. That geometric bound, however, leaves open two key dynamical questions at finite magnetization: what magnetization is needed to populate negative-energy states at finite reconnection outflow speeds, and how the plasma supply governs the integrated negative-energy production power. At fixed magnetic flux, reducing the mass loading raises the magnetization and accelerates reconnection outflows, but simultaneously depletes the plasma enthalpy available to carry negative energy. This competition challenges the naive expectation that stronger magnetization always enhances energy extraction, raising a central question: does increasing the magnetization necessarily boost the integrated negative-energy production power, or is there an optimal intermediate regime?

In this work, we address this question by coupling stationary, axisymmetric cold GRMHD inflows along split-monopole magnetic surfaces with a local relativistic fast-reconnection model. Along each magnetic surface, the plasma density, velocity, magnetic field, and local magnetization are jointly determined by conservation laws and regularity at the fast-magnetosonic (FM) critical point \cite{camenzind1986,camenzind1987,Takahashi1990,beskin1992}. In addition to numerical finite-loading solutions, we derive a closed-form high-magnetization (HM) solution that factorizes the limiting upstream structure from the overall plasma supply. This analytic background explains the saturation of the local extraction efficiency and yields parameter-free, semi-analytic predictions for the finite-magnetization onset thresholds and integrated power.

Our central finding is a sharp contrast between local efficiency and global output: while the local extraction efficiency rises monotonically and saturates with magnetization, the integrated reconnection power \(P_{\rm rec}\) peaks at a finite mass loading---specifically at an intermediate horizon magnetization $\sigma_H$ about four to five times the onset threshold for negative-energy production---before decaying as \(P_{\rm rec}\propto\sigma_H^{-1/2}\) in the HM regime. For a rapidly spinning black hole with a near-equatorial reconnection site, this peak reaches approximately 52\% of the split-monopole Blandford--Znajek (BZ) power at fixed horizon magnetic flux. Without calibration against numerical power curves, the semi-analytic reduction reproduces the peak powers and optimal horizon magnetizations to within roughly 4\% and 7\%, respectively, as well as the asymptotic power law and its absolute normalization. Furthermore, it ties the optimal magnetization directly to the radial distribution of local negative-energy thresholds, showing that an intermediate-magnetization optimum is a generic outcome of the competition between negative-energy accessibility and plasma depletion. Taken together, these results bridge global GRMHD inflows and local reconnection energetics, offering a quantitative basis for interpreting horizon-scale flares and benchmarking numerical simulations.

The paper is organized as follows. Section~\ref{sec2} constructs the trans-fast GRMHD inflow model and derives its analytic HM limit. Section~\ref{sec3} analyzes plasmoid energetics, finite-magnetization production thresholds, and ballistic escape. Section~\ref{sec4} evaluates the integrated reconnection power and establishes the physical origin of the optimal mass loading. Section~\ref{sec:conclusions} summarizes our findings and discusses model limitations and astrophysical implications. Throughout, we adopt the metric signature $(-,+,+,+)$ and geometrized units with $G=c=1$, absorbing factors of $4\pi$ into the definition of the magnetic field.

\section{Magnetized plasma inflows}
\label{sec2}

On macroscopic scales, we construct a stationary, axisymmetric ideal-GRMHD solution that fixes the upstream four-velocity, density, magnetic field, and magnetization along prescribed magnetic surfaces. Reconnection is then treated as a localized nonideal process on scales much smaller than those over which the background varies.

\subsection{Trans-fast GRMHD inflows}
\label{sec2.1}

We consider a stationary, axisymmetric, circular spacetime with line element
$\dd s^2=g_{tt}\dd t^2+2g_{t\phi}\dd t\dd\phi+g_{\phi\phi}\dd\phi^2+g_{rr}\dd r^2+g_{\theta\theta}\dd\theta^2$,
where the metric components depend only on $r$ and $\theta$. This class includes the Kerr family in Boyer--Lindquist coordinates \cite{Carter:1968rr}.
For a stationary, axisymmetric ideal-GRMHD flow, the Faraday tensor can be written as
\begin{equation}
F= \kappa^{-1}\sqrt{-g}\,J\,\dd r\wedge\dd\theta
+\dd\psi\wedge\left[\,\dd\phi-\Omega_F\,\dd t\,\right]\,,
\end{equation}
where $\kappa\equiv g_{t\phi}^2-g_{tt}g_{\phi\phi}$. The flux function $\psi$ labels the magnetic surfaces, $\Omega_F$ is the field-line angular velocity and is constant on each magnetic surface, and the poloidal current $J$ is related to the toroidal field strength. Meanwhile, conservation of total energy-momentum and of rest mass ensures that the mass-loading parameter $j_m$, the total specific energy $\mathcal E$, and the total specific angular momentum $\mathcal L$ are conserved along each magnetic surface \cite{BekensteinNew}. For completeness, Appendix~\ref{app:inflow} lists their explicit expressions together with those of the poloidal current and the corotating vector $\zeta=\partial_t+\Omega_F\partial_\phi$.

The plasma is injected at a geometrically thin, axisymmetric loading surface located at the local maximum of $k_0\equiv-\zeta^2$ along the field line, where the poloidal velocity vanishes. Regularity of the toroidal field requires the plasma to corotate with the field lines at this surface, yielding $\zeta\cdot U=\Omega_F\mathcal L-\mathcal E=-\sqrt{k_0^{\rm load}}$. Once the poloidal geometry and field-line angular velocity are specified, the Bernoulli equation selects the inflow branch that starts at the loading surface and passes smoothly through both the Alfv\'en and FM points (see Appendix~\ref{app:inflow}). The loading condition fixes one combination of $\mathcal E$ and $\mathcal L$, while regularity at the FM point determines the remaining independent conserved quantity \cite{Song:2025mhj,Zhang:2026zyq}.

Given the magnetic geometry and loading, the flow solution fixes the magnetization throughout the inflow; the magnetization at a reconnection site is therefore not an independent input. The resulting family of regular trans-fast flow solutions is parametrized by the single mass-loading parameter $j_m$, or equivalently by the magnetization at any fixed position along the streamline. For plasma inflowing toward the event horizon, we adopt the horizon magnetization \(\sigma_H\equiv b_H^2/\rho_H\), where \(b_H\) and \(\rho_H\) are the comoving magnetic-field strength and rest-mass density at the horizon. The explicit relation between \(\sigma_H\) and \(j_m\) is given in Sec.~\ref{sec:kerr_inflow}.

\subsection{High-magnetization limit}
\label{sec:weak_loading}

High upstream magnetization favors relativistic reconnection and facilitates access to negative-Killing-energy states. Such regimes can be approximated by the vanishing-mass-loading limit, \(j_m\to 0\), which we refer to as the HM limit. In this limit, the poloidal magnetic geometry is held fixed while the plasma density is depleted.

To make the flow structure explicit, we consider the inflow branch with an outward-directed poloidal field, \(j_m<0\). From the ideal-MHD condition and the definition of the corotating field-line vector \(\zeta\), the comoving magnetic field is
\begin{equation}
	\label{eq:b_covariant}
	b^\mu=\frac{B_p}{U_p}
	\left[\zeta^\mu+(\zeta\cdot U)U^\mu\right],
\end{equation}
where \(B_p^2 \equiv \kappa^{-1}[g^{rr}(\partial_r\psi)^2+g^{\theta\theta}(\partial_\theta\psi)^2]\) denotes the poloidal-field strength. Combining the normalization of the fluid four-velocity with the ideal-MHD condition yields
\begin{equation}
	\label{eq:Up_b2_general}
	U_p^2=
	\frac{D}{k_0+J^2/(\kappa B_p^2)}\,,
	\quad
	b^2=k_0B_p^2+\frac{J^2}{\kappa},
\end{equation}
where \(D(r)\equiv k_0^{\rm load}-k_0(r)\) and \(U_p\equiv\sqrt{U^rU_r + U^\theta U_\theta}\) is the poloidal four-velocity magnitude. The mass-loading relation then gives
\begin{equation}
	\label{eq:sigma_general}
	\rho=|j_m|\sqrt{\frac{b^2}{D}}\,,
	\quad
	\sigma\equiv\frac{b^2}{\rho}=\frac{\sqrt{b^2D}}{|j_m|}.
\end{equation}
Eqs.~\eqref{eq:Up_b2_general} and \eqref{eq:sigma_general} hold for arbitrary mass loading in the adopted cold-flow model and relate the current distribution to the upstream plasma supply.

In the HM limit, the current distribution becomes independent of the plasma supply. Conservation of total specific angular momentum yields \(J-J_H=j_m(U_\phi-U_{\phi,H})\), where the subscript \(H\) denotes horizon values. Provided that \(U_\phi\) remains bounded along the HM sequence and \(J_H\) approaches a finite limit as \(j_m\to0\), the right-hand side vanishes and the poloidal current approaches a field-line constant \(J_0\). The value of \(J_0\) is fixed by horizon regularity and asymptotic current matching (Sec.~\ref{sec:kerr_inflow}). The magnetic geometry, loading condition, and constant current \(J_0\) then determine the limiting profiles algebraically.

Here and below, a tilde denotes the value of an upstream quantity in the HM limit. For \(D>0\) and a finite, nonzero horizon magnetic field, evaluating Eq..~\eqref{eq:sigma_general} at the horizon in the HM limit yields
\begin{equation}
	\label{eq:sigmaH_weak}
	\sigma_H\sim\frac{K_H}{|j_m|}\,,
	\quad
	K_H\equiv\sqrt{\tilde b_H^2 D_H}\,,
\end{equation}
where \(D_H\equiv D(r_+)\). The normalized magnetization consequently approaches a loading-independent profile,
\begin{equation}
	\label{eq:f_weak}
	\tilde{f}\,\equiv\,
	\lim_{j_m\to0}\frac{\sigma}{\sigma_H}
	=
	\sqrt{\frac{\tilde{b}^2D}{\tilde{b}_H^2D_H}}\,,
\end{equation}
such that \(\sigma\simeq\sigma_H \tilde{f}\) in the HM regime. Thus, the overall magnetization scale is controlled by the plasma supply, whereas its normalized spatial distribution is determined by the limiting upstream structure. In particular, at a fixed location with \(D>0\), the magnetic-field strength approaches a finite limiting value while the density decreases in proportion to \(|j_m|\). The increase in magnetization along the HM sequence is therefore driven primarily by plasma depletion rather than by magnetic-field amplification.

The HM solution also determines the Killing-energy projections that govern the plasmoid energetics. In the HM limit, contracting \(b^\mu\) in Eq..~\eqref{eq:b_covariant} with the stationary Killing vector \(\partial_t\) and using the loading condition yields
\begin{equation}
	\label{eq:e_weak}
	\begin{aligned}
		\tilde{U}_t
		&=\frac{\zeta_t\sqrt{k_0^{\rm load}}+\Omega_FJ_0\sqrt{\tilde{b}^{-2}D}}{k_0}\,,\\
		|\tilde{\ell}_t|
		&=\frac{|\zeta_t-\tilde{U}_t\sqrt{k_0^{\rm load}}|}{\sqrt D}\,,
	\end{aligned}
\end{equation}
where \(\zeta_t=g_{tt}+\Omega_Fg_{t\phi}\), and \(\ell_t\) is the projection of the normalized magnetic-field direction \(\ell^\mu=b^\mu/\sqrt{b^2}\) onto the stationary Killing vector. At a light surface, where \(k_0=0\), the expression for \(\tilde{U}_t\) is defined by its regular limit on the physical inflow branch. Together with \(\tilde{b}^2\) and \(\tilde{f}\), these projections provide the upstream profiles required for the semi-analytic reconnection model in Sec.~\ref{sec3}.

The HM solution does not solve the full transfield equilibrium problem. Nevertheless, it separates the limiting upstream structure from the overall plasma supply and requires no additional fitting parameters once the magnetospheric configuration is specified. In the following subsection, we specialize this formulation to Kerr split-monopole inflows and assess its accuracy against regular finite-loading trans-fast solutions.

\begin{figure}[htbp]
	\centering
	\includegraphics[trim={1mm 1mm 0mm 1mm},
	clip, width=3.35in]{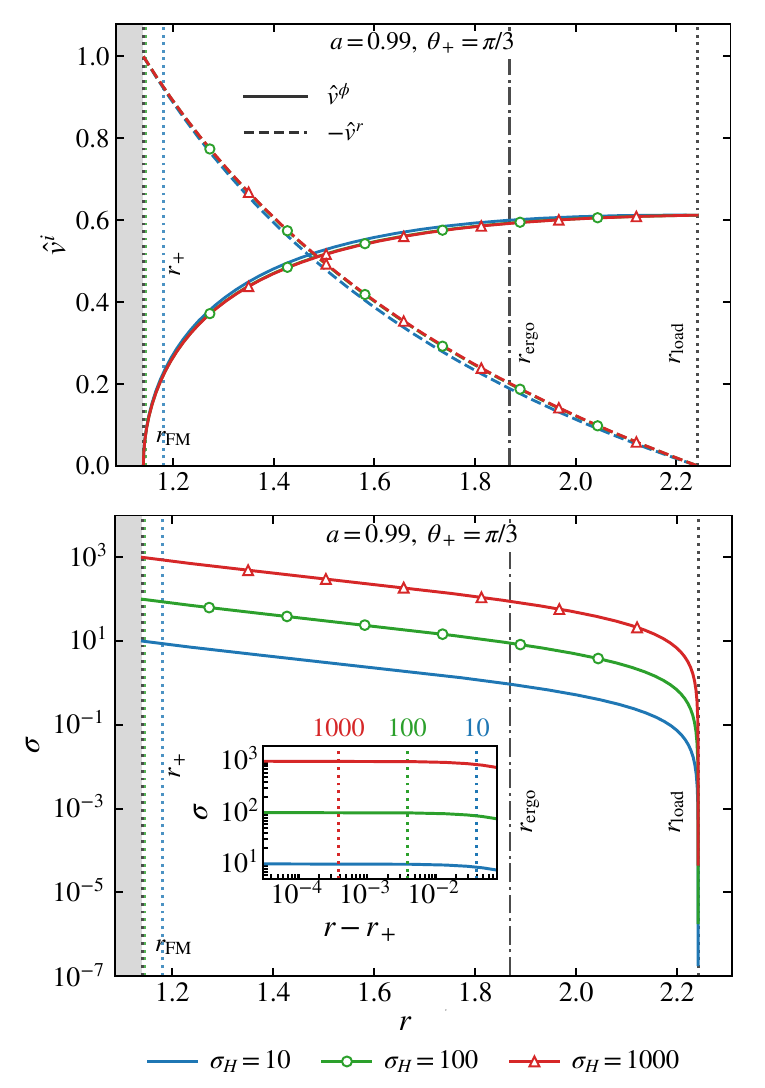}
	\caption{Radial profiles of the ZAMO-measured three-velocity and local magnetization for cold trans-fast GRMHD inflows with $a=0.99$ and $\theta_+=\pi/3$.
	\textbf{Top:} Azimuthal velocity $\hat v^\phi$ (solid lines) and inward radial velocity $-\hat v^r$ (dashed lines).
	\textbf{Bottom:} Local magnetization $\sigma$.
	The inset shows the locations of the fast-magnetosonic points $r_{\rm FM}$.
	Blue, green, and red curves correspond to horizon magnetizations $\sigma_H=10$, $100$, and $1000$, respectively.}
	\label{fig:inflow}
\end{figure}

\subsection{Split-monopole magnetosphere}
\label{sec:kerr_inflow}

For magnetized inflows in Kerr spacetime, we set the black-hole mass to $M=1$, so that $a$ is the dimensionless spin parameter. In Boyer--Lindquist coordinates, we introduce the metric functions $\Sigma=r^2+a^2\cos^2\theta$ and $\Delta=r^2-2r+a^2$. The outer and inner horizons are located at $r_\pm=1\pm\sqrt{1-a^2}$, respectively, while the outer stationary limit surface lies at $r_{\rm ergo}=1+\sqrt{1-a^2\cos^2\theta}$.

For the upstream magnetosphere, we adopt a prescribed split-monopole poloidal magnetic geometry \cite{Komissarov:2004qu,Komissarov:2005wj,Tchekhovskoy:2009da}. In the northern hemisphere, the magnetic flux function takes the form
\begin{equation}
	\label{eq:psi}
	\psi(\theta)=\psi_0(1-\cos\theta)\,.
\end{equation}
The magnetic surfaces are therefore radial and can be labeled by their horizon colatitude $\theta=\theta_+$. The normalization $\psi_0$ sets the overall magnetic-field strength. Rescaling $\psi_0$ and simultaneously adjusting the plasma density and mass loading leaves the dimensionless flow structure and magnetization unchanged. We therefore set $\psi_0=1$ unless otherwise specified.

Regularity of the EM field at the future horizon requires the current function to satisfy the Znajek condition \cite{Znajekmnras}, $J_H=(\Omega_F-\Omega_H)2r_+\sin^2\theta_+/\Sigma_H$, where $\Omega_H=a/(2r_+)$ is the angular velocity of the horizon. To obtain a tractable prescription for the field-line rotation, we match the horizon current to the asymptotic Michel-type current of a magnetically dominated monopolar outflow. Imposing $J_H=-\Omega_F\sin^2\theta_+$ yields
\begin{equation}
	\label{eq:OmegaF}
	\Omega_F=\frac{a}{2r_++\Sigma_H}\,.
\end{equation}
This prescription fixes the field-line angular velocity and the horizon current without solving the transfield equation. In the HM limit, the current becomes constant along each magnetic surface, with $J_0=-\Omega_F\sin^2\theta_+$. At finite mass loading, however, its radial distribution must be determined from the inflow solution.

For the adopted magnetic geometry, the poloidal magnetic-field strength $B_p$ and the metric factor $\kappa$ take the split-monopole forms $B_p^2=(\Sigma\Delta)^{-1}$ and $\kappa=\Delta\sin^2\theta_+$. Substituting these expressions and the field-line rotation law into the HM relations of Sec.~\ref{sec:weak_loading}, we obtain the closed-form HM magnetic-field profile
\begin{equation}
	\label{eq:b2_weak_analytic}
	\tilde{b}^2(r)=
	\frac{
		[1-(a\Omega_F\sin^2\theta_+)^2]
		(r-r_-\cos^2\theta_+)
	}{
		\Sigma^2(r-r_-)
	}\,.
\end{equation}
This expression is manifestly regular at the future horizon and remains finite there for a nonextremal Kerr black hole. The remaining HM profiles follow directly from the general relations derived in Sec.~\ref{sec:weak_loading}.

The near-horizon relation between \(\sigma_H\) and \(j_m\) at arbitrary finite loading follows from horizon regularity of the inflow (see Appendix~\ref{app:near_horizon} for the derivation). For the adopted Kerr split-monopole geometry, it is
\begin{equation}
	\label{eq:sigmaH_main}
	\sigma_H=\frac{b_H^2}{\rho_H}
	=\frac{D_H}{|j_m|\sqrt{\Sigma_H}\,A_H}\,,
\end{equation}
where \(\Sigma_H\equiv\Sigma(r_+,\theta_+)\), and \(A_H\) is the finite amplitude of the near-horizon poloidal four-velocity, \(U_p=A_H/\sqrt{\Delta}+\mathcal O(\sqrt{\Delta})\); its explicit form is given by Eq..~\eqref{eq:AH}. Thus \(\sigma_H\) is fixed by the same plasma supply that controls the local enthalpy.

Along each prescribed magnetic surface, we obtain a sequence of regular trans-fast solutions by varying the mass-loading parameter $j_m$ while keeping the magnetic geometry and field-line rotation law fixed. Since the horizon magnetization $\sigma_H$ varies monotonically with mass loading along the solution family considered here, we use it to label the inflow solutions. Fig.~\ref{fig:inflow} illustrates the radial structure of representative inflows with $a=0.99$ and $\theta_+=\pi/3$. To characterize their local motion, we use the orthonormal frame of a zero-angular-momentum observer (ZAMO). Hatted quantities denote components measured in this frame; the explicit tetrad is given in Appendix~\ref{app_tetrad}.

As shown in the upper panel of Fig.~\ref{fig:inflow}, the plasma accelerates inward from the loading surface, passes smoothly through the FM point, and approaches the horizon with predominantly radial motion. The velocity profiles for $\sigma_H=100$ and $1000$ nearly coincide, consistent with the emergence of the loading-independent velocity structure predicted by the HM solution. By contrast, the local magnetization, shown in the lower panel, increases toward the black hole and remains strongly dependent on mass loading even when the velocity profiles become nearly indistinguishable. This distinction reflects the separation between the limiting flow structure and the overall plasma supply established in Sec.~\ref{sec:weak_loading}.

\begin{figure}[htbp]
	\centering
	\includegraphics[trim={1mm 2mm 0mm 1mm},
	clip, width=3.1in]{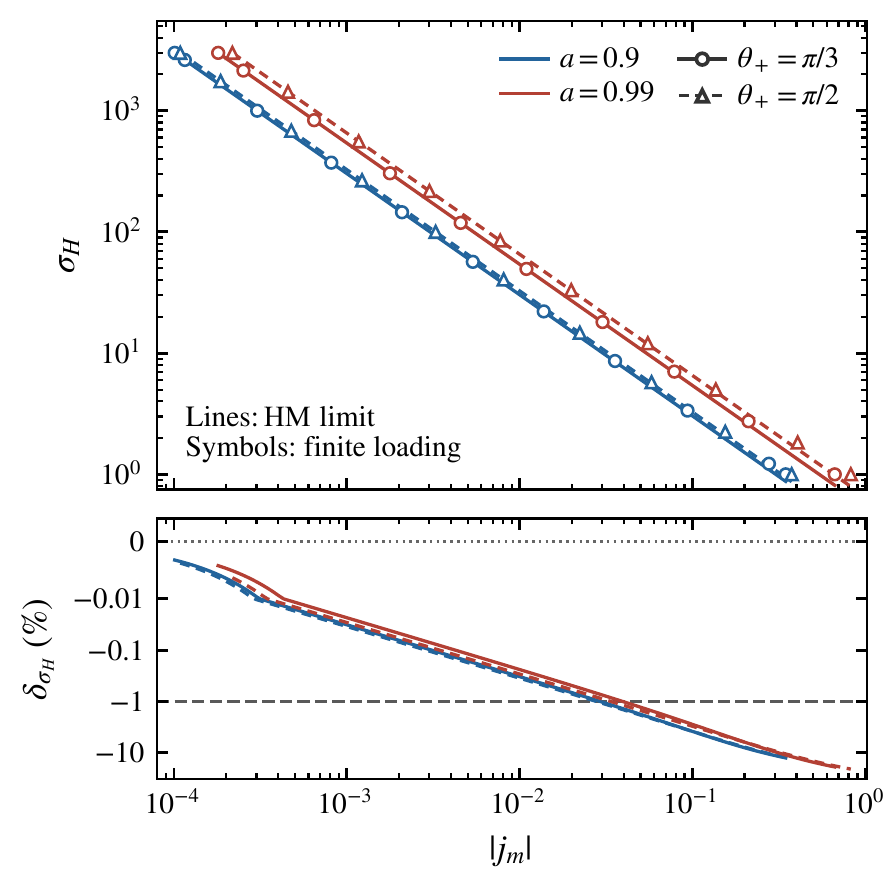}
	\caption{Horizon magnetization as a function of the absolute mass-loading parameter for cold trans-fast GRMHD inflows with different black-hole spins and magnetic-surface colatitudes.
	The upper panel compares the numerical solutions (symbols) with the analytic HM prediction, $\sigma_H^{\rm HM}=K_H/|j_m|$ (lines), where $K_H$ is fixed independently by Eq..~\eqref{eq:sigmaH_weak}.
	The lower panel shows the relative deviation $\delta_{\sigma_H}=\sigma_H^{\rm HM}/\sigma_H-1$.}
	\label{fig:sigmaH}
\end{figure}

Fig.~\ref{fig:sigmaH} quantitatively tests the inverse-loading relation derived in Sec.~\ref{sec:weak_loading}. For $|j_m|<0.02$, the relative deviations between the four sets of numerical solutions and the HM predictions are below $1\%$. As the mass loading decreases, the numerical horizon magnetization approaches the analytic prediction $\sigma_H^{\rm HM}=K_H/|j_m|$, confirming the inverse-loading scaling and the independently predicted normalization. In addition, the HM prediction generally underestimates the numerical horizon magnetization, reflecting the finite-loading modification of the comoving magnetic-field strength at the horizon, since $\sigma_H^{\rm HM}/\sigma_H=\tilde{b}_H/b_H$ under the adopted loading condition.

The numerical solutions converge toward the limiting profiles of $b^2$, $f\equiv\sigma/\sigma_H$, and the Killing-energy projections as the horizon magnetization increases; see Appendix~\ref{app:weak_loading_accuracy} for a detailed assessment of these profiles. The relevant upstream kinematics also remain well approximated by the HM solution at finite magnetization. Even at the moderate magnetizations corresponding to the reconnection power maxima analyzed in Sec.~\ref{sec4}, the maximum relative deviations of $U_t$ and $\ell_t$ within the negative-energy production regions reach at most $1.03\%$ and $0.77\%$, respectively, across the six spin--colatitude configurations considered. These results support the use of the HM solution beyond the asymptotic regime.

\section{Reconnection-driven Penrose process}
\label{sec3}

We model magnetic reconnection in these magnetized inflows using a local prescription and examine the energetics and subsequent ballistic motion of the resulting plasmoids.

\subsection{Reconnection model}
\label{sec:local_reconnection}

Magnetic reconnection is associated with transient magnetic structures not captured by the ideal-GRMHD description. Local magnetic-field distortions produce oppositely directed fields and thin current sheets, as observed in high-resolution simulations \cite{Ripperda:2020bpz,Ripperda:2021zpn}. We consider a localized reconnection layer embedded in the stationary upstream GRMHD background, without modeling its formation. We assume that the layer is small compared with the local curvature and background-variation scales, so that the upstream plasma state can be regarded as locally uniform.

In the rest frame of the upstream plasma, the relativistic fast-reconnection prescription predicts the outflow speed
\begin{equation}
	\label{eq:vout}
	v_{\rm out}^2=\frac{\sigma}{\sigma+\Lambda}\,,
	\quad
	\Lambda\equiv
	\frac{(1+\lambda^2)^2}{(1-\lambda^2)^3}\,,
\end{equation}
where \(\sigma\) is the local upstream magnetization at the reconnection site and \(\lambda\) characterizes the aspect ratio of the reconnection layer \cite{Liu:2016sqd}. We adopt the fiducial value \(\lambda=0.49\) throughout. In the upstream comoving frame, we assume that two plasmoids with equal enthalpy weights are ejected in opposite directions along the reconnecting magnetic field. Their four-velocities are
\begin{equation}
	\label{eq:plasmoid_velocity}
	u^\mu_{(s)}=
	\gamma_{\rm out}
	\left(U^\mu+s v_{\rm out}\ell^\mu\right)\,,
	\quad s=\pm1\,,
\end{equation}
where \(\gamma_{\rm out}=(1-v_{\rm out}^2)^{-1/2}\) is the outflow Lorentz factor. The plasmoid kinematics are thus determined by the upstream four-velocity, the magnetic-field direction, and the magnetization-dependent reconnection outflow speed.

Following the perfect-fluid treatment of the reconnection ejecta in Ref.~\cite{Koide:2008xr}, we characterize their energetics by the energy at infinity per unit enthalpy,
\begin{equation}
	\label{eq:eps}
	\varepsilon_{(s)}=-u_{t,(s)}-p'/u^t_{(s)}\,,
\end{equation}
where \(p'\) is the ratio of the pressure to the enthalpy density inside the plasmoid.\footnote{The thermodynamic state of the reconnection ejecta need not coincide with that of the cold upstream plasma, since magnetic dissipation can generate internal energy as well as bulk kinetic energy.} We adopt the cold-plasmoid approximation, \(p'=0\), motivated by the suppression of the pressure contribution in two relevant limits. At a fixed exterior reconnection site, the pressure term scales as \(\mathcal O(\sigma^{-1/2})\) in the HM limit for a regular limiting background. For a regular plasmoid approaching the horizon at finite magnetization, the same term vanishes as \(\mathcal O(\Delta)\). These scalings follow from the asymptotic expansions in Appendix~\ref{app:pressure_correction}.

\subsection{Local extraction efficiency}
\label{sec:plasmoid_energetics}

\begin{figure*}[htbp]
	\centering
	\includegraphics[trim={1mm 6mm 1mm 1mm},
	clip, width=6.7in]{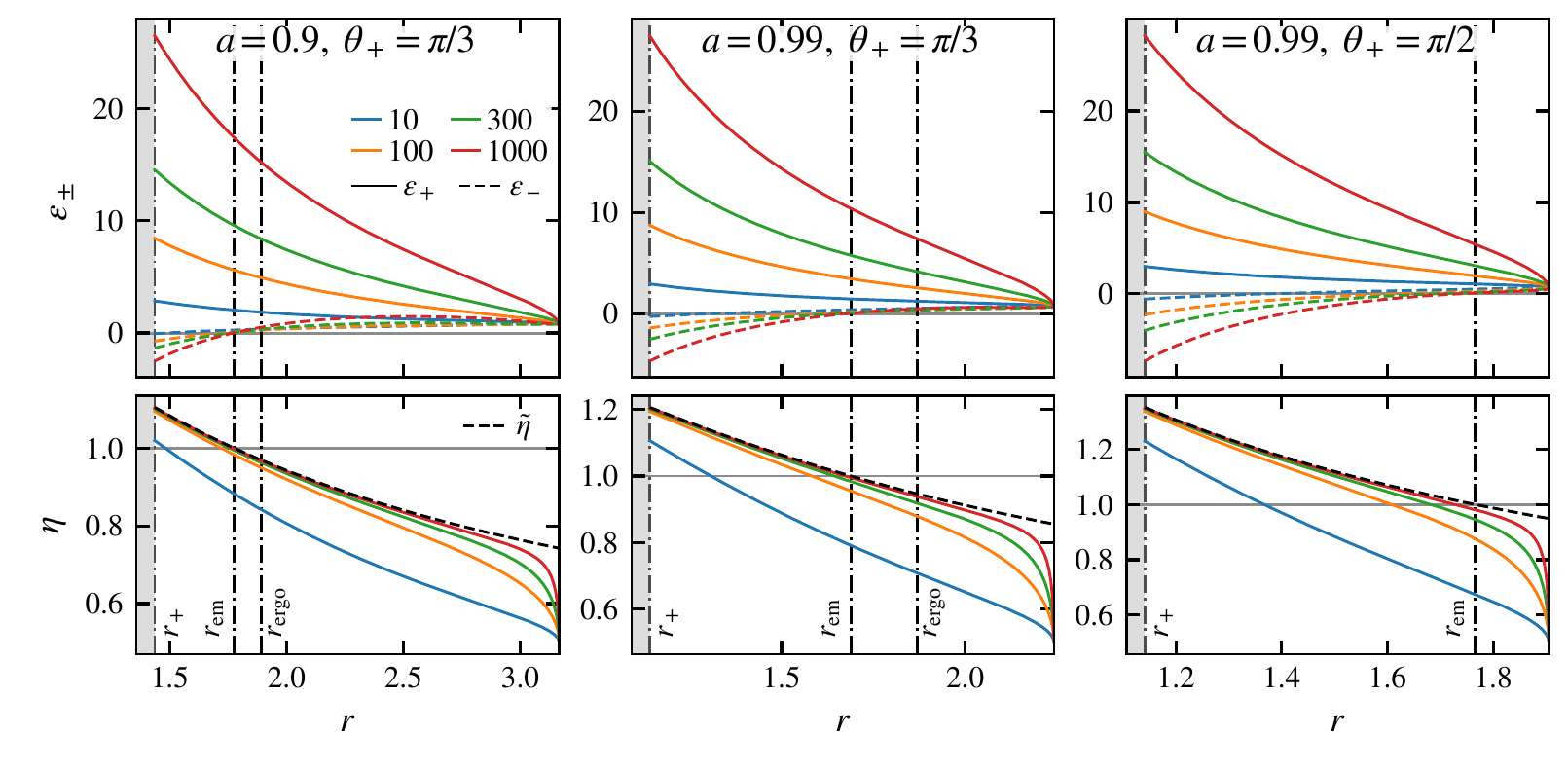}
	\caption{Radial profiles of the plasmoid energies at infinity per unit enthalpy, \(\varepsilon_\pm\) (top panels), and the local extraction efficiency \(\eta\) (bottom panels), for different black-hole spins, magnetic-surface colatitudes, and horizon magnetizations. Different colors distinguish the horizon magnetizations \(\sigma_H\); the black dashed curves in the bottom panels show the limiting extraction efficiency \(\tilde{\eta}(r)\) independently predicted by the HM solution. The vertical reference lines indicate the spacetime ergosurface \(r_{\rm ergo}\) and the outer EM ergosurface \(r_{\rm em}\) obtained from the HM solution. The horizontal gray line at \(\eta=1\) marks the threshold for local negative-energy production.}
	\label{fig_eps_eta}
\end{figure*}

Under the cold-plasmoid approximation, Eq..~\eqref{eq:eps} reduces to \(\varepsilon_{(s)}=-\gamma_{\rm out}\left(U_t+s v_{\rm out}\ell_t\right)\), which depends on the projections of the stationary Killing vector onto the upstream four-velocity and the field direction. Ordering the two branches as \(\varepsilon_+=\max_s\varepsilon_{(s)}\) and \(\varepsilon_-=\min_s\varepsilon_{(s)}\), the local energy-extraction efficiency is \cite{Comisso:2020ykg}
\begin{equation}
	\label{eq:eta_ext}
	\eta\equiv
	\frac{\varepsilon_+}{\varepsilon_++\varepsilon_-}
	=\frac{1}{2}
	\left(1 - v_{\rm out}\frac{|\ell_t|}{U_t}\right).
\end{equation}
For upstream states with positive bulk Killing energy, \(-U_t>0\), the total energy of the two ejecta is positive. The condition \(\eta >1\) is therefore equivalent to the production of a negative-energy plasmoid, \(\varepsilon_-<0\).

The accessibility of negative-energy states is subject to a geometric restriction established in our companion work \cite{Wan:2026aio}. Since the plasmoid velocities lie in the tangent plane of the upstream EM field sheet, they cannot access all negative-energy directions permitted by the spacetime ergoregion. Specifically, the condition for negative-energy production is
\begin{equation}
	\label{eq:neg_con}
	\mathcal Q_F\,>\, \frac{\Lambda U_t^2}{\sigma}\,,
\end{equation}
where \(\mathcal Q_F\equiv \ell_t^2-U_t^2\) is the squared norm of the projection of the Killing vector onto the field-sheet tangent plane. In the ultrarelativistic limit, this condition becomes \(\mathcal Q_F>0\), which defines an EM ergoregion in which field-guided negative-energy states exist. 
For the Kerr split monopole, the boundary of this region is given by
\begin{equation}
	\label{eq:magnetosphere_bound}
	\left(2r-\Sigma\right)\left(k_0\sin^2\theta_+ +\Sigma J^2\right)
	>\Delta\Sigma\,\Omega_F^2\sin^4\theta_+.
\end{equation}
The outer boundary of this region is the EM ergosurface \(r_{\rm em}\).

Fig.~\ref{fig_eps_eta} shows the energies and local extraction efficiency of plasmoids generated at different radial locations along the trans-fast inflows. For comparison, \(r_{\rm em}\), determined from the HM solution, is also indicated as a geometric reference for the finite-loading results.

As the reconnection site approaches the horizon, the energy separation between the two ejecta increases. Within the EM ergoregion of the corresponding upstream state, sufficiently fast reconnection outflows allow the lower-energy branch to acquire negative Killing energy. The local extraction efficiency consequently exceeds unity and approaches a finite value toward the horizon. Moreover, increasing the black-hole spin or moving the reconnection site toward the equatorial plane generally enhances negative-energy production and the local extraction efficiency.

The influence of mass loading is evident in the different magnetization dependences of the plasmoid energies and the extraction efficiency. A higher magnetization increases the reconnection outflow speed and enhances the energy separation between the two ejecta. Nevertheless, the local extraction efficiency becomes progressively less sensitive to mass loading as the horizon magnetization increases. As illustrated in the bottom panels of Fig.~\ref{fig_eps_eta}, the efficiency profiles for highly magnetized inflows approach a limiting radial distribution. The HM solution derived in Sec.~\ref{sec:weak_loading} explains this saturation. In this limit, the local extraction efficiency is \(\tilde{\eta}=(\tilde{U}_t-|\tilde{\ell}_t|)(2\tilde{U}_t)^{-1}\), so the limiting efficiency is determined entirely by the geometry and kinematics of the analytic upstream background, independent of mass inertia.

\begin{table}
    \centering
    \setlength{\tabcolsep}{8pt} 
    \setlength{\aboverulesep}{2pt}    
    \setlength{\belowrulesep}{2pt}   
	\begin{tabular}{ccccc}
		\toprule
		\(a\) & \(0.8\) & \(0.9\) & \(0.99\) & \(0.9999\) \\
		\midrule
		\(\theta_+=\pi/3\)
		& \(1.0639\) & \(1.1049\) & \(1.2061\) & \(1.2318\) \\
		\(\theta_+=\pi/2\)
		& \(1.0943\) & \(1.1604\) & \(1.3523\) & \(1.4448\) \\
		\bottomrule
	\end{tabular}
	\caption{Analytically predicted horizon values of the local extraction efficiency \(\tilde{\eta}_H\) in the HM limit, evaluated using Eq..~\eqref{eq:eta_ext_H_weak} for different black-hole spins and magnetic-surface colatitudes. The equatorial values are understood as the limit from the northern hemisphere.}
	\label{tab1}
\end{table}

The horizon value of the limiting efficiency has a simple analytic expression. Combining the near-horizon behavior with the HM solution, we obtain
\begin{equation}
	\label{eq:eta_ext_H_weak}
	\tilde{\eta}_H\,=\,
	\frac{1}{2}
	\left[
	1+
	\frac{\big|\sqrt{k_0^{\rm load}-k_0^H}-\nu \sqrt{k_0^{\rm load}}\big|}
	{\sqrt{k_0^{\rm load}}-\nu\sqrt{k_0^{\rm load}-k_0^H}}
	\right],
\end{equation}
where \(\nu\equiv\Omega_F(2r_+\Omega_H \tilde{b}_H)^{-1}\). Under the cold loading condition, \(\tilde{\eta}_H\) depends only on the black-hole spin and the magnetic-surface colatitude. Table~\ref{tab1} summarizes the horizon efficiencies for representative spins and magnetic-surface colatitudes. The limiting efficiency increases with spin and is higher at the equator than at \(\theta_+=\pi/3\). For a nearly extremal black hole with \(a=0.9999\), the equatorial horizon efficiency reaches \(1.4448\).

\subsection{Negative-energy production and plasmoid escape}
\label{sec:plasmoid_escape}

\begin{figure*}[htbp]
	\centering
	\includegraphics[trim={1mm 6mm 1mm 1mm},
	clip, width=6.7in]{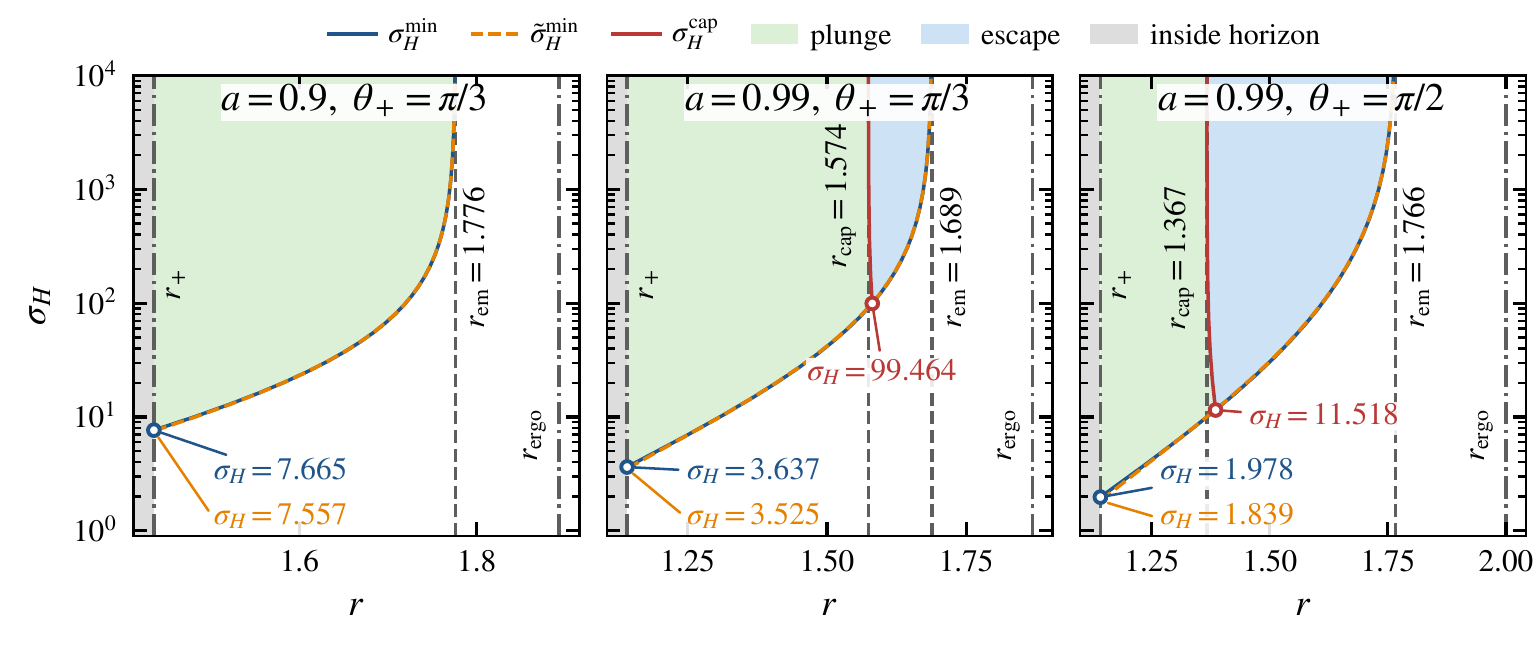}
	\caption{Regions of negative-energy production and direct ballistic escape in the \((r,\sigma_H)\) parameter space for different black-hole spins and magnetic-surface colatitudes. The blue solid and orange dashed curves denote the local negative-energy production thresholds from the finite-loading GRMHD solutions (\(\sigma_H^{\min}\)) and the semi-analytic prediction (\(\tilde{\sigma}_H^{\min}\)), respectively. The red solid curves indicate the ballistic-escape boundaries \(\sigma_H^{\rm cap}(r)\) of the positive-energy branch within the negative-energy production region, approaching the limiting capture radius \(r_{\rm cap}\) in the HM limit, with red circles marking the escape onset threshold \(\sigma_H^{\rm esc}\). Green shading indicates negative-energy production without direct escape of the positive-energy counterpart, blue shading indicates configurations permitting both negative-energy production and ballistic escape to infinity, and gray shading marks the interior of the event horizon \(r_+\). The unshaded regions do not satisfy the negative-energy production condition.}
	\label{fig:neg_cap}
\end{figure*}

We next examine how mass loading regulates the production of negative-energy plasmoids and whether their positive-energy counterparts can escape to infinity. 
At each reconnection site $r$, we define the local threshold for negative-energy production as \(\sigma_H^{\min}(r)\equiv\inf\{\sigma_H\,\big|\,\varepsilon_-(r;\sigma_H)<0\}\), which denotes the minimum horizon magnetization required to produce a negative-energy plasmoid. The \textit{onset threshold} along the magnetic surface is then defined as $\sigma_H^c\equiv\inf_{r>r_+}\sigma_H^{\min}(r)$, the lowest horizon magnetization at which negative-energy production becomes possible outside the event horizon.

In general, both thresholds depend on the finite-loading GRMHD solutions, since the local magnetization and the Killing-energy projections entering Eq..~\eqref{eq:neg_con} vary with mass loading. 
The HM solution derived in Sec.~\ref{sec:weak_loading} provides a semi-analytic approximation to these thresholds. Approximating the local magnetization by $\sigma(r;\sigma_H)\simeq\sigma_H\tilde{f}(r)$ and replacing the upstream Killing-energy projections by their HM limits, we obtain the negative-energy condition within the EM ergoregion:
\begin{equation}
	\label{eq:Sc}
	\sigma_H>\tilde{\sigma}_{H}^{\min}(r)\,,
	\quad
	\tilde{\sigma}_H^{\min}(r)\equiv
	\frac{\Lambda\tilde{U}_t^2(r)}
	{\tilde{f}(r)\tilde{\mathcal{Q}}_F(r)}\,.
\end{equation}
The local threshold diverges as the EM ergosurface is approached from within, where $\tilde{\mathcal{Q}}_F\to0^+$. This behavior reflects the geometric restriction on negative-energy accessibility established in our companion work~\cite{Wan:2026aio}.
The corresponding semi-analytic onset threshold is then defined as $\tilde{\sigma}_H^c\,\equiv\,\inf_r\tilde{\sigma}_H^{\min}(r)$, where the infimum is taken over the EM ergoregion of the HM solution. Since $\tilde{\sigma}_H^{\min}(r)$ approaches its infimum in the exterior limit $r\to r_+$ and $\tilde{f}(r_+)=1$, the onset threshold can be expressed directly in terms of the limiting horizon efficiency derived in Sec.~\ref{sec:plasmoid_energetics},
\begin{equation}
	\label{eq:S0_H_analytic}
	\tilde{\sigma}_H^c
	\,=\,
	\frac{\Lambda\tilde{U}_{t,H}^2}
	{\tilde{\mathcal{Q}}_{F,H}}
	\,=\,
	\frac{\Lambda}
	{4\tilde{\eta}_H(\tilde{\eta}_H-1)}\,.
\end{equation}
Eq.~\eqref{eq:S0_H_analytic} establishes a direct connection between the limiting extraction efficiency and the onset of negative-energy production at finite magnetization. A higher limiting horizon efficiency corresponds to a lower magnetization threshold, allowing negative-energy plasmoids to be produced under heavier mass loading.

\begin{table}[htbp]
    \centering
    \setlength{\tabcolsep}{11pt} 
    \setlength{\aboverulesep}{2pt}    
    \setlength{\belowrulesep}{2pt}
	\begin{tabular}{ccccc}
		\toprule
		\(a\) & \(\theta_+\) &
		\(\sigma_H^c\) &
		\(\tilde{\sigma}_H^c\) &
		\(\delta_{\sigma_H^c}(\%)\) \\
		\midrule
		\(0.8\)  & \(\pi/3\)   & \(12.982\) & \(12.894\) & \(-0.68\) \\
		\(0.8\)  & \(\pi/2\) & \(8.586\)  & \(8.486\)  & \(-1.16\) \\
		\(0.9\)  & \(\pi/3\)   & \(7.665\)  & \(7.557\)  & \(-1.41\) \\
		\(0.9\)  & \(\pi/2\) & \(4.828\)  & \(4.708\)  & \(-2.49\) \\
		\(0.99\) & \(\pi/3\)   & \(3.637\)  & \(3.525\)  & \(-3.05\) \\
		\(0.99\) & \(\pi/2\) & \(1.978\)  & \(1.839\)  & \(-7.03\) \\
		\bottomrule
	\end{tabular}
	\caption{Comparison between the onset thresholds estimated from the finite-loading GRMHD solutions and the semi-analytic prediction in Eq..~\eqref{eq:S0_H_analytic}. The relative deviation is defined as \(\delta_{\sigma_H^c}=\tilde{\sigma}_H^c/\sigma_{H}^c-1\) and is expressed in percent.}
	\label{tab:critical_magnetization}
\end{table}

Fig.~\ref{fig:neg_cap} compares the radial profiles of $\sigma_H^{\min}(r)$ obtained from the finite-loading GRMHD solutions with the predictions of Eq..~\eqref{eq:Sc}. The semi-analytic model captures the radial dependence of the local thresholds, including their rapid increase toward the EM ergosurface. The corresponding onset thresholds are summarized in Table~\ref{tab:critical_magnetization}. For all six configurations, the semi-analytic model slightly underestimates $\sigma_H^c$, with relative deviations of approximately $0.7\%$--$7.0\%$. The discrepancy increases toward rapidly rotating, nearly equatorial configurations, where negative-energy production becomes accessible at relatively low magnetization and finite-loading corrections to the HM solution become more significant. Nevertheless, the agreement indicates that the HM solution provides a reliable estimate of the onset of negative-energy production even at moderately high magnetizations.

Negative-energy production, however, does not guarantee that the positive-energy counterpart can escape to infinity. Following previous ballistic treatments of reconnection ejecta \cite{Chen:2024ggq}, we approximate the plasmoids as neutral test particles moving on timelike geodesics after leaving the reconnection layer. Their initial four-velocities are given by Eq..~\eqref{eq:plasmoid_velocity}. For the higher-energy branch, the conserved energy per unit rest mass is \(E_g=-u_{t,+}\). See Appendix~\ref{app:geodesic_escape} for explicit expressions for the axial angular momentum, Carter constant, initial radial velocity, and radial potential. Escape to infinity requires \(E_g\geq1\) and a radially accessible trajectory connecting the reconnection site to infinity; in particular, an initially inward-directed plasmoid must encounter an accessible exterior turning point before escaping.

In the adopted split-monopole geometry, the initial radial motion is fixed by the field-sheet structure. In regions where \(k_0\leq0\), both ejecta are initially directed inward at finite magnetization (see Appendix~\ref{app:geodesic_escape} for the field-sheet derivation). Escape from such regions therefore requires a subsequent reversal of the radial motion. The capture--escape separatrix associated with the radial potential barrier is characterized by an unstable spherical orbit,
\begin{equation}
	\label{eq:spherical_orbit}
	R(r_{\rm sph})=R'(r_{\rm sph})=0\,,
	\quad
	R''(r_{\rm sph})>0\,,
\end{equation}
provided that the critical orbit is accessible from the initial position and radial direction. Here \(R(r)\) is the radial potential, whose normalized form \(R(r)/E_g^2\) is given explicitly in Appendix~\ref{app:geodesic_escape}. In practice, we determine the final fate of the positive-energy plasmoid by integrating timelike geodesics for different initial conditions, terminating the integration at \(r=r_++10^{-5}\) or \(r=1000\) for capture and escape, respectively.

In the HM limit, \(u^\mu_{(s)}/\gamma_{\rm out}\) approaches the null direction \(\tilde{U}^\mu+s\tilde{\ell}^\mu\), while \(E_g\) diverges for the positive-energy branch at a fixed reconnection site with nonzero limiting Killing energy and \(\tilde{f}>0\). The rest-mass contribution \(r^2/E_g^2\) then vanishes, and the normalized radial potential \(R(r)/E_g^2\) reduces to the null potential analyzed in our companion work \cite{Wan:2026aio}; the geodesic formulation is given in Appendix~\ref{app:geodesic_escape}. The finite-magnetization escape boundaries therefore approach the corresponding null-geodesic boundaries as the mass loading decreases.

Fig.~\ref{fig:neg_cap} shows the combined restrictions imposed by negative-energy production and ballistic escape. The limiting capture radius \(r_{\rm cap}\) denotes the radial capture--escape boundary of the positive-energy branch in the HM limit, while the finite-magnetization escape boundary is denoted by \(\sigma_H^{\rm cap}(r)\). Increasing the black-hole spin or moving the reconnection site toward the equatorial plane generally lowers the magnetization threshold for negative-energy production and expands the region that permits direct escape. Conversely, for lower spins or smaller colatitudes, the overlap between the two regions shrinks and may disappear within the explored range of mass loading, consistent with the geometric escape restrictions identified in our companion work.

\section{Optimal magnetization and negative-energy production}
\label{sec4}

\subsection{Integrated power}
\label{sec:reconnection_power}

Having established the conditions for negative-energy production and ballistic escape, we now investigate how plasma mass loading regulates the integrated rate of negative-energy production. Unlike the local extraction efficiency, which depends only on the energy partition between the two exhausts, the integrated production rate also depends on the plasma enthalpy supplied to the reconnection layer. This distinction becomes crucial when magnetization is increased by depleting the plasma supply at fixed magnetic flux.

Following the phenomenological prescription of Ref.~\cite{Camilloni:2024tny}, we quantify the reconnection-driven production of negative Killing energy with the power estimate
\begin{equation}
	\label{eq:prec}
	P_{\rm rec}=
	\int_{\mathcal A}
	v_{\rm in}f_{\rm act}w[-\varepsilon_-]_+
	\,\dd\mathcal A\,,
\end{equation}
where $w$ is the upstream comoving enthalpy density (with $w=\rho$ in the cold limit), $[x]_+\equiv\max(x,0)$ selects the negative-energy branch, and $\dd\mathcal{A}=2\pi\sqrt{g_{rr}g_{\phi\phi}}\,\dd r$ is the proper area element of a prescribed axisymmetric conical surface on a constant-time slice.
We adopt a fiducial reconnection inflow speed $v_{\rm in}\simeq 0.1$. 
The activity factor $0\leq f_{\rm act}\leq1$ parametrizes the fraction of the energetically allowed region undergoing active reconnection, and we adopt $f_{\rm act}=1$ in what follows.

Throughout this work, we refer to $P_{\rm rec}$ as the reconnection power. It measures the magnitude of negative Killing energy produced at the reconnection layer under the adopted local plasma-supply and area-weighting prescription. Following this convention, we omit any additional conversion factor between local reconnection time and asymptotic Killing time, so that $P_{\rm rec}$ isolates how mass loading regulates negative-energy production independently of the ejecta's subsequent transport.

\begin{figure}[t]
	\centering
	\includegraphics[trim={1mm 3mm 0mm 1mm},
	clip, width=3.4in]{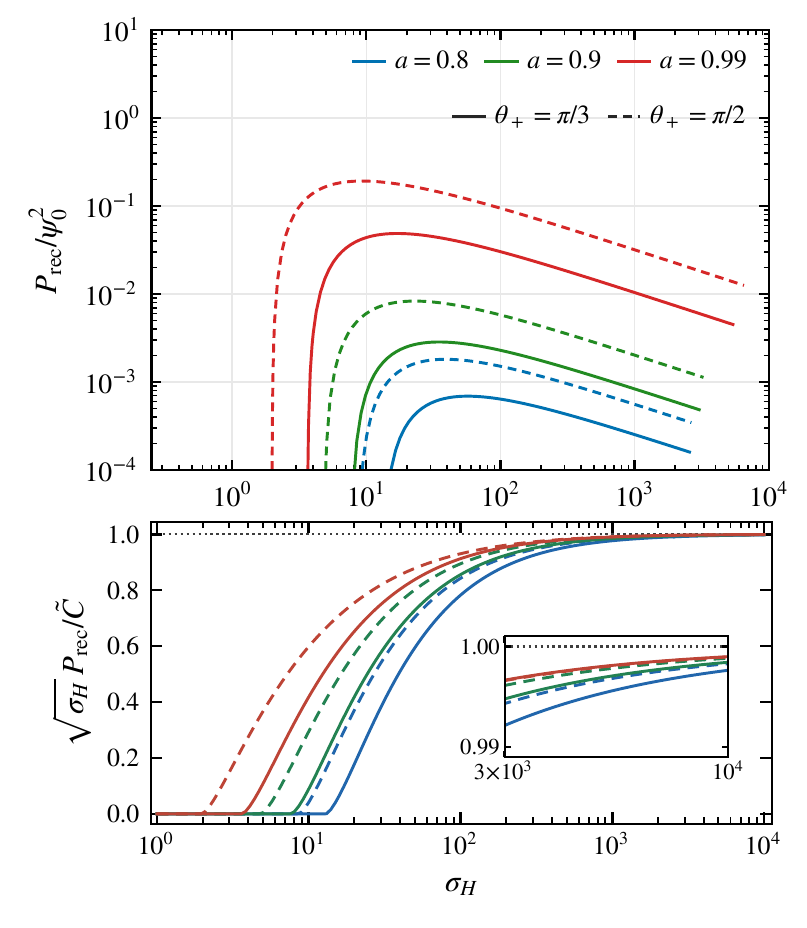}
	\caption{Reconnection power as a function of the horizon magnetization \(\sigma_H\).
	\textbf{Top:} Power normalized by the squared magnetic-flux normalization, \(P_{\rm rec}/\psi_0^2\).
	\textbf{Bottom:} Compensated power \(\sqrt{\sigma_H}\,P_{\rm rec}/\tilde{C}\), where \(\tilde{C}\) is independently predicted from the HM solution in Eq..~\eqref{eq:power_asymptotic_coefficient}.
	Different colors distinguish the black-hole spins, while solid and dashed curves correspond to magnetic-surface colatitudes of \(\pi/3\) and \(\pi/2\), respectively.
	The power is evaluated using the finite-loading trans-fast GRMHD solutions and the prescription in Eq..~\eqref{eq:prec}.}
	\label{fig:prec}
\end{figure}

The upper panel of Fig.~\ref{fig:prec} reveals a nonmonotonic dependence of the reconnection power on the horizon magnetization.
The power vanishes below the onset threshold \(\sigma_H^c\), increases as negative-energy production becomes accessible, and then decreases in the HM regime.
Consequently, the reconnection power reaches a maximum at a finite horizon magnetization, defining the \textit{optimal horizon magnetization} \(\sigma_H^*\).

This nonmonotonic behavior contrasts with the monotonic rise and saturation of the local extraction efficiency discussed in Sec.~\ref{sec:plasmoid_energetics}.
At fixed magnetic-flux normalization, reducing the mass loading favors relativistic reconnection and negative-energy production but simultaneously depletes the plasma enthalpy available to participate in reconnection.
The competition between these two effects gives rise to the power maximum.
In particular, the power approaches a \(\sigma_H^{-1/2}\) scaling in the HM regime.
We quantify the semi-analytic power, its asymptotic decay and normalization (shown in the lower panel of Fig.~\ref{fig:prec}), and the physical origin of the power maximum in the following subsections.

In addition, increasing the black-hole spin or moving the reconnection surface toward the equatorial plane lowers both \(\sigma_H^c\) and \(\sigma_H^*\), while enhancing the maximum reconnection power.
For reference, we compare the maximum reconnection power with the higher-order approximation to the Blandford--Znajek power for a split-monopole magnetic configuration \cite{Blandford:1977ds,Tchekhovskoy:2009ba},
\begin{equation}
	\label{eq:PBZ}
	P_{\rm BZ}\simeq
	\frac{2\pi}{3}\psi_0^2\Omega_H^2
	\left(1+1.38\Omega_H^2-9.2\Omega_H^4\right).
\end{equation}
Under a consistent rescaling of the magnetic flux, plasma density, and mass loading at fixed dimensionless flow structure and magnetization, both powers scale as \(\psi_0^2\).
The ratio \(P_{\rm rec}/P_{\rm BZ}\) therefore provides a reference measure of the reconnection power relative to the EM extraction power associated with the same horizon magnetic-flux normalization.

As summarized in Table~\ref{tab:optimal_loading}, the maximum reconnection power is below the BZ benchmark for all six configurations examined.
Nevertheless, it becomes comparable in magnitude for rapidly rotating, nearly equatorial configurations, reaching approximately \(52\%\) of the reference BZ power at \(a=0.99\) and \(\theta_+=\pi/2\).
Although this ratio depends on the adopted reconnection geometry, activity factor, and rate prescription, it indicates that reconnection can provide a substantial negative-energy production channel under favorable magnetospheric conditions.

The magnetization that maximizes the integrated negative-energy power can lie below the threshold for ballistic escape. For $a=0.99$ and $\theta_+=\pi/2$, the power peaks at $\sigma_H^*\simeq9.28$, whereas the first positive-energy ejecta capable of escaping to infinity appear only at the escape onset threshold $\sigma_H^{\rm esc}\equiv\inf_r\sigma_H^{\rm cap}(r)\simeq 11.52$ (marked by the red circle in Fig.~\ref{fig:neg_cap}). 
The separation is considerably larger at $\theta_+=\pi/3$, where the corresponding magnetizations are approximately $17.04$ and $99.46$, respectively. 
These results distinguish three characteristic plasma conditions associated with the onset of negative-energy production, its maximum integrated rate, and the onset of direct ballistic escape. 
In particular, maximizing the integrated negative-energy power does not guarantee efficient outward energy transport.

\subsection{Semi-analytic model and asymptotic behavior}

\begin{table*}[htbp]
    \centering
    \setlength{\tabcolsep}{8pt} 
    \setlength{\aboverulesep}{2pt}    
    \setlength{\belowrulesep}{2pt}
	\begin{tabular}{cccccccc}
		\toprule
		\(a\) & \(\theta_+\) &
		\(\sigma_{H}^*\) &
		\(\tilde{\sigma}_H^*\) &
		\(\sigma_H^*/\sigma_H^c\) &
		\(10^3P_{\rm rec}^{\max}/\psi_0^2\) &
		\(10^3P_{\rm semi}^{\max}/\psi_0^2\) &
		\(P_{\rm rec}^{\max}/P_{\rm BZ}\) \\
		\midrule
		\(0.8\)  & \(\pi/3\)   & \(56.925\) & \(56.977\) & \(4.385\) & \(0.6910\)  & \(0.6896\)  & \(0.50\%\) \\
		\(0.8\)  & \(\pi/2\) & \(38.887\) & \(38.990\) & \(4.529\) & \(1.8140\)  & \(1.8074\)  & \(1.32\%\) \\
		\(0.9\)  & \(\pi/3\)   & \(34.922\) & \(35.055\) & \(4.556\) & \(2.8529\)  & \(2.8397\)  & \(1.33\%\) \\
		\(0.9\)  & \(\pi/2\) & \(22.924\) & \(23.142\) & \(4.748\) & \(8.3204\)  & \(8.2499\)  & \(3.86\%\) \\
		\(0.99\) & \(\pi/3\)   & \(17.036\) & \(17.388\) & \(4.685\) & \(48.824\)  & \(48.114\)  & \(13.26\%\) \\
		\(0.99\) & \(\pi/2\) & \(9.284\)  & \(9.875\)  & \(4.694\) & \(192.580\) & \(185.182\) & \(52.32\%\) \\
		\bottomrule
	\end{tabular}
	\caption{Comparison between the optimal horizon magnetizations and maximum reconnection powers obtained from the finite-loading GRMHD solutions and the semi-analytic model in Eq..~\eqref{eq:power_semi}. The onset thresholds are given in Table~\ref{tab:critical_magnetization}.
		The last column gives the ratio of the maximum numerical reconnection power to the reference BZ power.
		All results adopt the same magnetic-flux normalization and reconnection-rate prescription.}
	\label{tab:optimal_loading}
\end{table*}

To understand the dependence of the reconnection power on mass loading, we approximate the local magnetization by \(\sigma(r;\sigma_H)\simeq \sigma_H \tilde{f}(r)\) and replace the remaining upstream profiles by their limiting values \(\tilde{b}^2\), \(\tilde{U}_t\), and \(\tilde{\ell}_t\).
Retaining the finite-magnetization dependence of the reconnection outflow, Eq..~\eqref{eq:prec} becomes
\begin{equation}
	\label{eq:power_semi}
	P_{\rm semi}=\frac{1}{\sqrt{\sigma_H}}
	\int_{\tilde{\mathcal Q}_F>0} W(r)
	\left[1-\frac{\tilde{\sigma}_H^{\min}}{\sigma_H}\right]_+
	G(r,\sigma_H)\,\dd r\,,
\end{equation}
where
\begin{equation}
\begin{aligned}
	\label{eq:power_weight}
	&W(r)=\frac{v_{\rm in} f_{\rm act}\tilde{b}^2
		(|\tilde{\ell}_t|+\tilde{U}_t)
	}{
		\sqrt{\Lambda \tilde{f}}
	}
	\frac{\dd\mathcal A}{\dd r}\,, \\
	&G(r,\sigma_H)=
	\frac{|\tilde{\ell}_t|-\tilde{U}_t}
	{|\tilde{\ell}_t|-\tilde{U}_t\sqrt{1+\Lambda(\sigma_H\tilde{f})^{-1}}}\,.
\end{aligned}
\end{equation}
The weight \(W(r)\) characterizes the radial distribution of the asymptotic power contribution, while \(G(r,\sigma_H)\) accounts for the finite-outflow-speed correction and approaches unity as \(\sigma_H\to\infty\).

Eq.~\eqref{eq:power_semi} describes the competing effects that determine the power maximum.
Increasing \(\sigma_H\) enlarges the radial region in which negative-energy production is possible and reduces the finite-magnetization suppression of the local negative energy.
Conversely, the factor \(\sigma_H^{-1/2}\) reflects the depletion of the plasma supply in the HM regime.
All radial profiles entering this expression are determined analytically once the black-hole spin, magnetic geometry, field-line rotation, and loading prescription are specified.
No parameters are calibrated against the finite-loading power curves.

Table~\ref{tab:optimal_loading} compares the results for all six configurations.
The semi-analytic model reproduces the maximum power and the corresponding optimal horizon magnetization within approximately \(4\%\) and \(7\%\), respectively.
The discrepancy is largest for the rapidly rotating, nearly equatorial configuration, for which the optimal magnetization is lowest and finite-loading corrections to the analytic background are most significant.
The agreement indicates that the HM solution remains accurate beyond its strictly asymptotic regime, consistent with the small deviations of the upstream Killing-energy projections within the negative-energy production region (see Appendix~\ref{app:weak_loading_accuracy}).

In the HM limit, the finite-magnetization correction \(G(r,\sigma_H)\) approaches unity, and the negative-energy production region approaches the EM ergoregion of the limiting background.
Provided that the radial weight \(W(r)\) is integrable, the semi-analytic power in Eq..~\eqref{eq:power_semi} satisfies \(P_{\rm semi}\sim \tilde{C} \sigma_H^{-1/2}\), with the asymptotic normalization given by
\begin{equation}
	\label{eq:power_asymptotic_coefficient}
	\tilde C=
	\int_{\tilde{\mathcal Q}_F(r)>0}W(r)\,\dd r\,.
\end{equation}
Both the asymptotic exponent and its normalization are determined independently of the finite-loading power data.
Physically, at fixed magnetic-flux normalization, the available plasma enthalpy decreases as \(\sigma_H^{-1}\), whereas the magnitude of the negative energy per unit enthalpy increases as \(\sigma_H^{1/2}\) within the EM ergoregion.
Their product therefore decreases as \(\sigma_H^{-1/2}\), despite the saturation of the local extraction efficiency.

The lower panel of Fig.~\ref{fig:prec} tests this prediction against the finite-loading GRMHD results. 
At the highest magnetizations examined, the numerical logarithmic power slopes lie between approximately \(-0.499\) and \(-0.496\), and the compensated power satisfies \(\sqrt{\sigma_H}P_{\rm rec}/\tilde{C}\simeq 0.997\text{--}0.999\).
The agreement thus extends beyond the asymptotic exponent to its independently predicted normalization, providing a quantitative validation of the HM solution.

\subsection{Physical origin of the optimal magnetization}

The physical origin of the optimal magnetization can be understood directly from the local negative-energy thresholds.
To isolate the leading competition between negative-energy production and plasma depletion, we set $G(r,\sigma_H)\simeq 1$ in Eq..~\eqref{eq:power_semi}.
At a fixed reconnection site, the resulting radial power density is
\begin{equation}
	\mathcal{P}_0(r;\sigma_H)=
	\frac{W(r)}{\sqrt{\sigma_H}}
	\left[
	1-\frac{\tilde{\sigma}_H^{\min}(r)}{\sigma_H}
	\right]_+ .
\end{equation}
Above the local threshold, the increasing accessibility of negative-energy states competes with the declining plasma supply.
Maximizing this expression with respect to $\sigma_H$ gives $\sigma_{H,\rm loc}^{*}=3\tilde{\sigma}_H^{\min}$.
Thus, each reconnection site contributes most efficiently when the horizon magnetization reaches three times its local onset threshold.
At this point, the threshold factor has reached two-thirds of its asymptotic value, and further gains in negative-energy production per unit enthalpy are offset by plasma depletion.

Since different radial locations have different thresholds, their power contributions reach their maxima at different magnetizations.
The integrated power peaks when the increasing contributions from higher-threshold regions balance the declining contributions from lower-threshold regions. Maximizing the integrated power yields
\begin{equation}
	\sigma_{H,0}^{*}=
	\frac{
		3\displaystyle
		\int_{\tilde{\sigma}_H^{\min}<\sigma_{H,0}^{*}}
		W(r)\tilde{\sigma}_H^{\min}(r)\,\dd r
	}{
		\displaystyle
		\int_{\tilde{\sigma}_H^{\min}<\sigma_{H,0}^{*}}
		W(r)\,\dd r
	}=3\langle\tilde{\sigma}_H^{\min}\rangle_W\,.
	\label{eq:optimal_sigma}
\end{equation}
The global optimum is therefore a weighted average of the local optimal magnetizations. This relation is implicit because the contributing radial domain depends on the optimum itself.

Since the local thresholds satisfy $\tilde{\sigma}_H^{\min}(r)\geq\tilde{\sigma}_H^{c}$, the simplified model implies $\sigma_{H,0}^{*}\geq 3\tilde{\sigma}_H^{c}$.
The lower bound also extends to the full semi-analytic model under the adopted reconnection prescription.
For upstream states with $-U_t>0$, the finite-outflow-speed correction in Eq..~\eqref{eq:power_weight} satisfies $0<G<1$ and $\partial G/\partial\sigma_H>0$.
Consequently, every active radial contribution continues to increase for $\sigma_H<3\tilde{\sigma}_H^{c}$, so the full semi-analytic power maximum must occur at $\tilde{\sigma}_H^{*}>3\tilde{\sigma}_H^{c}$.
The finite-speed correction modifies the precise location of the maximum while preserving the lower bound imposed by the onset of negative-energy production.

For the six configurations considered here, $\langle\tilde{\sigma}_H^{\min}\rangle_W/\tilde{\sigma}_H^{c}\simeq1.44$--$1.60$, corresponding to an optimal magnetization approximately $4.3$--$4.8$ times the onset threshold.
This estimate explains the characteristic peak locations found in the finite-loading GRMHD solutions, showing that the normalized peak location $\sigma_H^*/\sigma_H^c$ encodes both the local competition between negative-energy accessibility and plasma depletion and the radial distribution of local thresholds, with its precise value set by the magnetospheric configuration and reconnection prescription.

\section{Conclusions and outlook}
\label{sec:conclusions}

We have investigated the reconnection-driven Penrose process in a mass-loaded Kerr magnetosphere by coupling global, trans-fast GRMHD inflows with a local relativistic fast-reconnection model. Along radial magnetic surfaces, conservation laws and fast-magnetosonic regularity jointly fix the flow velocity, plasma density, magnetic field, and magnetization. This framework extends the purely geometric analysis of our companion study \cite{Wan:2026aio} by quantifying how the upstream plasma supply governs both the realization of negative-energy states and their integrated production power.

The analytic HM solution provides a compact, predictive description of strongly magnetized inflows. As mass loading decreases at fixed magnetic flux, the poloidal current approaches a field-line constant, while the flow velocity, magnetic field, and Killing-energy projections converge to analytic radial profiles. The horizon magnetization scales inversely with the mass-loading parameter, and the local magnetization factorizes into a loading-independent spatial profile times the overall plasma supply---demonstrating that high magnetization in this regime arises primarily from plasma depletion rather than magnetic-field amplification. This limiting background establishes a quantitative bridge between the EM ergoregion and finite-magnetization reconnection energetics: field-sheet geometry sets the outer boundary of negative-energy accessibility, whereas finite outflow speeds impose a local magnetization threshold. The HM reduction reproduces the numerical onset thresholds to within 0.7\%--7\%, explains the high-magnetization saturation of the local extraction efficiency, and yields a closed-form horizon efficiency reaching 1.4448 on an equatorial surface at near-extremal spin ($a=0.9999$).

Our central result is that the integrated reconnection power peaks at a finite horizon magnetization, in stark contrast to the monotonic rise and saturation of the local efficiency. This nonmonotonicity reflects a fundamental competition: higher magnetization expands access to negative-energy states, whereas lower mass loading depletes the plasma enthalpy available to populate them. Without calibration against the numerical power curves, the semi-analytic model reproduces the peak power and optimal magnetization \(\sigma_H^*\) to within roughly 4\% and 7\%, respectively, across all six configurations examined. At leading order, \(\sigma_H^*\) equals three times the weighted mean local threshold---corresponding to four to five times the onset threshold across our parameter space---with finite-outflow-speed corrections shifting the exact peak while preserving this range. At high magnetization, the numerical solutions recover both the asymptotic scaling \(P_{\rm rec}\propto\sigma_H^{-1/2}\) and its independently predicted normalization to better than 1\%. For a near-equatorial reconnection layer around a rapidly spinning black hole ($a = 0.99$), the peak power reaches about 52\% of the reference BZ power at fixed horizon magnetic flux, confirming that reconnection can serve as an energetically significant spin-extraction channel.

Our analysis of ballistic ejecta transport further separates negative-energy production from net outward energy extraction. Producing a negative-energy plasmoid does not automatically ensure that its positive-energy counterpart escapes to infinity: capture boundaries restrict outward transport, particularly at lower spins and higher latitudes, where escape imposes stricter requirements on black-hole spin and magnetization. Notably, the power-maximizing magnetization \(\sigma_H^*\) can lie below the threshold for direct ballistic escape, distinguishing three characteristic regimes---onset of negative-energy production, peak integrated production power, and onset of direct escape. Maximizing the integrated negative-energy production rate therefore does not guarantee efficient outward energy transport.

Several idealizations point to natural extensions for future work. First, our prescribed split-monopole geometry and fixed field-line rotation should be tested in self-consistent GRMHD equilibria and dynamical current sheets incorporating guide fields and disk--jet plasma exchange \cite{Sanchez-Maes:2026olb,Praharaj:2026load}. Second, the cold, ballistic plasmoid approximation omits pair creation, radiative cooling, and internal thermal pressure; in systems such as M87* and Sagittarius~A*, self-regulated pair cascades and radiative cooling jointly set the upstream magnetization and negative-energy yield \cite{Kimura:2022,Hakobyan:2023,Crinquand:2022ogr,Xia:2026cool}, while reconnection itself can produce pairs that load black-hole jets \cite{Oikawa:2026pair,Oikawa:2026load}. Finally, magnetically arrested flux eruptions generate transient current sheets spanning a broad range of local magnetizations \cite{Ripperda:2021zpn,Scepi:2022}, suggesting that negative-energy plasmoid production---and the accompanying bursts of energized outgoing plasmoids \cite{ElMellah:2023sun,Aimar:2023kzj,Hakobyan:2025ywq}---may peak at intermediate magnetization. Split-hotspot light curves \cite{Zhao:2025probe} and GRMHD/GRPIC simulations that directly diagnose negative-energy fluxes \cite{Meringolo:2025bdu} offer concrete ways to test this prediction. Determining whether astrophysical black-hole magnetospheres naturally operate near this intermediate-magnetization optimum remains a central question.

\begin{acknowledgments}
This work is partly supported by NSFC Grants No.~12275004, No.~12588101, No.~12605115, No.~12547123, and No.~12205104. This work is also financially supported by the Ningbo Science and Technology Bureau under program grant No.~2024DJRC010009. P. Li is also supported by the startup funding of South China University of Technology.
\end{acknowledgments}

\appendix
\setcounter{secnumdepth}{2}

\section{Cold trans-fast GRMHD inflow}
\label{app:inflow}

This Appendix collects the ideal-GRMHD equations and intermediate relations used in Sec.~\ref{sec2}. 
The dynamics of an ideal magnetofluid are governed by the conservation of energy-momentum \(\nabla_\mu T^{\mu\nu}=0\) and rest mass \(\nabla_\mu(\rho U^\mu)=0\), together with the homogeneous Maxwell equations \(\dd F=0\) and the ideal-MHD condition \(F_{\mu\nu}U^\nu=0\). The total stress-energy tensor is
\begin{equation}
	T^{\mu\nu}=
	(w+b^2)U^\mu U^\nu+
	\left(p+\frac{b^2}{2}\right)g^{\mu\nu}
	-b^\mu b^\nu,
\end{equation}
where \(U^\mu\) is the fluid four-velocity, \(\rho\) is the rest-mass density, and \(w\) and \(p\) are the comoving enthalpy density and pressure, respectively. The magnetic field in the fluid frame is \(b^\mu={}^\star F^{\nu\mu}U_\nu\). The ideal-MHD condition describes a degenerate, magnetically dominated Maxwell field, so \(U^\mu\) and the normalized field direction \(\ell^\mu=b^\mu/\sqrt{b^2}\) span the local field-sheet tangent plane, providing a direct connection to the geometric formulation of negative-energy accessibility \cite{Gralla:2014yja,Wan:2026aio}.

We consider a stationary, axisymmetric, circular spacetime. In coordinates adapted to the stationary and axial Killing vectors, an EM field with vanishing toroidal electric field can be written as
\begin{equation}
	F=F_{r\theta}\,\dd r\wedge\dd\theta
	+\dd\psi\wedge(\dd\phi-\Omega_F\,\dd t),
\end{equation}
where \(\psi(r,\theta)\) is the flux function, \(\Omega_F(\psi)\) is the field-line angular velocity, and \(F_{r\theta}\) encodes the toroidal magnetic-field component. For convenience, we also introduce the coordinate magnetic field \(B^\mu\equiv({}^\star F)^{\mu t}\), related to the comoving field by \(b^t=B^\mu U_\mu\) and \(b^i=(B^i+U^i b^t)/U^t\). This representation yields
\begin{equation}
	\label{eq:Bmu}
	B^{\mathcal P}
	=\tilde{\epsilon}_{\mathcal P\mathcal P'}
	\frac{\partial_{\mathcal P'}\psi}{\sqrt{-g}},
	\quad
	B^\phi=\frac{B^{\mathcal P}}{U^{\mathcal P}}
	(U^\phi-\Omega_F U^t),
\end{equation}
where \(\mathcal P,\mathcal P'\in\{r,\theta\}\) denote the poloidal coordinates and \(\tilde{\epsilon}_{r\theta}=1\). The second relation holds for either nonvanishing poloidal component, without summation over \(\mathcal P\).

In a stationary, axisymmetric ideal plasma, the conservation laws imply that the mass-loading parameter \(j_m\), the total specific energy \(\mathcal E\), and the total specific angular momentum \(\mathcal L\) are conserved along each magnetic surface outside the plasma-loading region. For the inflow branch considered here, these quantities are
\begin{equation}
	\label{eq:conserved}
	j_m=\rho\frac{U^r}{B^r},
	\quad
	\mathcal E=-hU_t-\frac{\Omega_F J}{j_m},
	\quad
	\mathcal L=hU_\phi-\frac{J}{j_m},
\end{equation}
where \(h=w/\rho\) is the specific enthalpy and \(J=\kappa B^\phi\) denotes the poloidal current, with \(\kappa=g_{t\phi}^2-g_{tt}g_{\phi\phi}\). Unlike the matter contributions \(-hU_t\) and \(hU_\phi\), the conserved quantities \(\mathcal E\) and \(\mathcal L\) include the EM transport of energy and angular momentum. The current function \(J\) is therefore not generally conserved along a magnetic surface at finite mass loading.

To specify the plasma-loading condition, we introduce the field-line corotating vector \(\zeta=\partial_t+\Omega_F\partial_\phi\) and its negative squared norm,
\begin{equation}
	\label{eq:k0}
	k_0\equiv-\zeta^2
	=-(g_{tt}+2g_{t\phi}\Omega_F+g_{\phi\phi}\Omega_F^2).
\end{equation}
We restrict attention to cold upstream plasma, \(h\to1\), and approximate the loading surface as a geometrically thin, axisymmetric launching surface.\footnote{The loading surface is treated as an idealized boundary of the source-free inflow rather than a resolved plasma-injection region. The detailed mass-injection process, including the regularization of the density near the loading surface, is beyond the scope of the present model.} The loading surface is located at the local maximum of \(k_0\) along the field line \cite{Song:2025mhj}, where the poloidal velocity \(U_p\equiv\sqrt{U^{\mathcal P}U_{\mathcal P}}\) approaches zero. Regularity of the toroidal magnetic field then requires the plasma to corotate with the magnetic field lines, \(U^\phi\to\Omega_F U^t\). Combining Eq..~\eqref{eq:conserved} with the normalization of the four-velocity gives the loading condition
\begin{equation}
	\label{eq:loading}
	\zeta\cdot U=\Omega_F\mathcal L-\mathcal E
	=-\sqrt{k_0^{\rm load}},
\end{equation}
where \(k_0^{\rm load}\) denotes the value of \(k_0\) at the thin loading surface.

Using the conserved quantities and the normalization \(U^\mu U_\mu=-1\), the dynamics along a magnetic surface reduce to a relativistic Bernoulli equation \cite{Nitta:1991ui,Song:2025mhj}. In the cold limit, the Bernoulli equation becomes a quartic algebraic equation for \(U_p\) \cite{camenzind1986,camenzind1987,Song:2025mhj},
\begin{equation}
	\label{eq:wind}
	(U_p^2+1)(k_0-m)^2
	=k_0^{\rm load}(k_0-2m)-k_2m^2,
\end{equation}
where
\begin{equation}
	\label{eq:k2m}
	k_2=-\frac{
		g_{tt}\mathcal L^2+
		2g_{t\phi}\mathcal E\mathcal L+
		g_{\phi\phi}\mathcal E^2}{\kappa},
	\quad
	m=\frac{|j_m|U_p}{B_p}.
\end{equation}
Here, \(m\) is the squared Alfv\'en Mach number and \(B_p=\sqrt{B^{\mathcal P}B_{\mathcal P}}\) is the magnitude of the poloidal component of the coordinate magnetic field.

The Bernoulli equation generally admits multiple algebraic branches, only a subset of which can describe a physical inflow. With the magnetic geometry and field-line angular velocity specified, we select the inflow branch that starts from the loading surface and smoothly crosses both the Alfv\'en and FM points \cite{Takahashi1991,okamoto1992}. The loading condition relates the conserved energy \(\mathcal E\) to the conserved angular momentum \(\mathcal L\), while regularity at the FM point determines the remaining independent conserved quantity. The resulting family of regular trans-fast solutions is parametrized by the mass loading \(j_m\).

\section{Local tetrads and magnetic-field orientation}
\label{app_tetrad}

We use local orthonormal tetrads to characterize the orientation of the upstream magnetic field. For the conical magnetic surfaces considered here, both the fluid motion and the comoving magnetic field lie in the radial--azimuthal plane.

We first introduce the orthonormal tetrad associated with the ZAMO,
\begin{equation}
	\label{eq:zamo-tetrad}
	\hat e_{(0)}^\mu=
	\alpha^{-1}
	\left[
	(\partial_t)^\mu+\omega(\partial_\phi)^\mu
	\right],
	\quad
	\hat e_{(i)}^\mu=(\partial_i)^\mu/\sqrt{g_{ii}},
\end{equation}
where \(i\in\{1,2,3\}\) labels the spatial Boyer--Lindquist coordinates \(\{r,\theta,\phi\}\), and no summation over $i$ is implied. The lapse function \(\alpha\), the frame-dragging angular velocity \(\omega\), and the fluid velocity measured by the ZAMO are defined below. A Lorentz boost along the fluid three-velocity yields the orthonormal tetrad comoving with the upstream flow \cite{Chen:2024ggq},
\begin{equation}
	\label{eq:comoving-tetrad}
	\begin{aligned}
		e_{[0]}&
		=\hat\gamma
		\left[
		\hat e_{(0)}
		+\hat v^r\hat e_{(1)}
		+\hat v^\phi\hat e_{(3)}
		\right],\\
		e_{[1]}&=
		\frac{1}{\hat v}
		\left[
		\hat v^\phi\hat e_{(1)}
		-\hat v^r\hat e_{(3)}
		\right],\quad e_{[2]}=\hat e_{(2)},\\
		e_{[3]}&=
		\hat\gamma
		\left[
		\hat v\hat e_{(0)}
		+\frac{\hat v^r}{\hat v}\hat e_{(1)}
		+\frac{\hat v^\phi}{\hat v}\hat e_{(3)}
		\right],
	\end{aligned}
\end{equation}
where \(\hat v=\sqrt{(\hat v^r)^2+(\hat v^\phi)^2}\) and \(\hat\gamma=(1-\hat v^2)^{-1/2}\). The spatial basis vector \(e_{[3]}\) is aligned with the direction of the fluid motion relative to the ZAMO, while \(e_{[1]}\) is orthogonal to it within the radial--azimuthal plane.

On these surfaces, the fluid four-velocity decomposes as \(U^\mu=\hat\gamma(\hat e_{(0)}^\mu+\hat v^r\hat e_{(1)}^\mu+\hat v^\phi\hat e_{(3)}^\mu)\), where
\begin{equation}
	\label{eq:zamo_velocity}
	\hat\gamma=\alpha U^t,\quad
	\hat v^r=
	\frac{\sqrt{g_{rr}}\,U^r}{\alpha U^t},
	\quad
	\hat v^\phi=
	\frac{\sqrt{g_{\phi\phi}}}{\alpha}
	\left(\frac{U^\phi}{U^t}-\omega\right) \,,
\end{equation}
with \(\omega=-g_{t\phi}/g_{\phi\phi}\) and \(\alpha=\sqrt{\kappa/g_{\phi\phi}}\) the frame-dragging angular velocity and lapse function, respectively. As in the main text, hatted quantities denote ZAMO-frame components.

Since \(b^\mu U_\mu=0\) and \(b^\theta=0\), the comoving magnetic four-vector decomposes as \(b^\mu=b^{[1]}e_{[1]}^\mu+b^{[3]}e_{[3]}^\mu\). We characterize the magnetic-field inclination relative to the longitudinal basis vector \(e_{[3]}\) by
\begin{equation}
	\tan\xi_B=b^{[1]}/b^{[3]},
\end{equation}
where \(\xi_B\) specifies the field orientation modulo \(\pi\). Combining the covariant expression for the magnetic four-vector in Eq..~\eqref{eq:b_covariant} with the comoving tetrad in Eq..~\eqref{eq:comoving-tetrad} yields
\begin{equation}
	\label{eq:xiB}
	\tan\xi_B=
	\frac{
		\sqrt{g_{rr}g_{\phi\phi}}
		(\omega-\Omega_F)U^r
	}{
		\alpha-\hat\gamma\sqrt{k_0^{\rm load}}
	}.
\end{equation}
This expression determines the local magnetic-field orientation directly from the upstream GRMHD solution. Its near-horizon limit and mass-loading dependence are examined in Appendix~\ref{app:near_horizon}.

\section{Near-horizon structure and asymptotic plasmoid energetics}
\label{app:near_horizon}

For the cold trans-fast inflows constructed in Sec.~\ref{sec2}, several Boyer--Lindquist components of both the fluid four-velocity and the magnetic field diverge as the horizon is approached; the scalar plasma quantities nevertheless remain finite for regular inflows.

\subsection{Flow velocity, density, and magnetization}

For a regular inflow approaching the future horizon of a nonextremal Kerr black hole, the poloidal four-velocity admits the asymptotic expansion
\begin{equation}
	\label{eq:UpH}
	U_p=\frac{A_H}{\sqrt{\Delta}}
	+\mathcal O(\sqrt{\Delta}),
\end{equation}
where \(A_H>0\) for the physical inflow branch. Substituting Eq..~\eqref{eq:UpH} into the Bernoulli equation and retaining the leading-order terms yields \cite{Zhang:2026zyq}
\begin{equation}
	\label{eq:AH}
	A_H=
	\frac{2r_+}{\sqrt{\Sigma_H}}
	(\mathcal E-\Omega_H\mathcal L)
	-
	\frac{G_H(\Omega_H-\Omega_F)^2}
	{|j_m|\sqrt{\Sigma_H}},
\end{equation}
where \(G_H\equiv g_{\phi\phi,H}=4r_+^2\sin^2\theta_+/\Sigma_H\).

For the prescribed split-monopole geometry, the poloidal component of the coordinate magnetic field is \(B_p=(\Sigma\Delta)^{-1/2}\) under the normalization \(\psi_0=1\). Since \(B_p\) and \(U_p\) exhibit the same leading-order divergence, the mass-loading relation gives a finite horizon density,
\begin{equation}
	\label{eq:rhoH}
	\rho_H=
	\lim_{r\to r_+}
	\frac{|j_m|B_p}{U_p}
	=
	\frac{|j_m|}
	{A_H\sqrt{\Sigma_H}}.
\end{equation}
The leading-order contravariant components of the four-velocity in Boyer--Lindquist coordinates are
\begin{equation}
	\label{eq:UH}
	U^\mu\simeq
	\frac{A_H}{\sqrt{\Sigma_H}\Delta}
	(2r_+,-\Delta,0,a).
\end{equation}
Thus, \(U^r\) approaches a finite negative value, whereas \(U^t\) and \(U^\phi\) diverge as \(\Delta^{-1}\). These divergences reflect the singular behavior of the Boyer--Lindquist coordinates at the horizon rather than a physical singularity of the inflow.

For the cold inflow in the northern hemisphere, the comoving magnetic four-vector is given by Eq..~\eqref{eq:b_covariant}. Combining this expression with Eqs.~\eqref{eq:UpH} and \eqref{eq:UH} yields the leading-order magnetic-field components,
\begin{equation}
	\label{eq:bH}
	b^\mu\simeq
	-\frac{\sqrt{k_0^{\rm load}}}{\Sigma_H\Delta}
	(2r_+,-\Delta,0,a).
\end{equation}
Although the temporal and azimuthal components diverge in Boyer--Lindquist coordinates, the squared magnetic-field strength \(b^2=B_p^2D/U_p^2\) remains finite and approaches
\begin{equation}
	\label{eq:b2H}
	b_H^2=
	\frac{D_H}{\Sigma_H A_H^2}.
\end{equation}

Combining Eqs.~\eqref{eq:rhoH} and \eqref{eq:b2H} gives the horizon magnetization relation in Eq..~\eqref{eq:sigmaH_main}. For a prescribed black-hole spin, magnetic geometry, field-line rotation law, and plasma-loading condition, the regular trans-fast solution determines \(A_H\) and hence \(\sigma_H\) for each mass-loading parameter. The horizon magnetization is therefore a derived property of the inflow rather than an independent model parameter. Eq.~\eqref{eq:sigmaH_main} holds for arbitrary finite mass loading within the adopted cold-flow model. Its HM limit and the corresponding analytic prediction for the normalization of the inverse-loading relation are discussed in Sec.~\ref{sec:weak_loading}.

We can also use the near-horizon expansion to evaluate the Killing-energy projections of the upstream flow. For a regular inflow crossing the future horizon, the negative of the contraction of the fluid four-velocity with the horizon generator is
\begin{equation}
	-U_{t,H}-\Omega_H U_{\phi,H}
	=-\frac{\Sigma_H U_H^r}{2r_+}
	=\frac{\sqrt{\Sigma_H}A_H}{2r_+}.
\end{equation}
In the HM limit, Eq..~\eqref{eq:b2_weak_analytic} yields \(\tilde{A}_H=\sqrt{D_H}/(\sqrt{\Sigma_H}\tilde{b}_H)\). Combining this relation with the cold loading condition \(U_t+\Omega_F U_\phi=-\sqrt{k_0^{\rm load}}\), we obtain
\begin{equation}
	\tilde{U}_{t,H}
	=
	\frac{-\Omega_H}{\Omega_H-\Omega_F}
	\left(\sqrt{k_0^{\rm load}}-\nu\sqrt{D_H}\right),
\end{equation}
where \(\nu=\Omega_F/(2r_+\Omega_H \tilde{b}_H)\). Furthermore, using \(\zeta_{t,H}=\Omega_H(\Omega_H-\Omega_F)G_H\), the magnetic Killing-energy projection becomes
\begin{equation}
	\tilde{\ell}_{t,H}
	=\frac{\Omega_H}{\Omega_H-\Omega_F}
	\left|\sqrt{D_H}-\nu \sqrt{k_0^{\rm load}} \right|.
\end{equation}
Substituting these expressions into Eq..~\eqref{eq:eta_ext} gives the analytic horizon efficiency in Eq..~\eqref{eq:eta_ext_H_weak}.

\subsection{Magnetic-field orientation}

\begin{figure*}[htbp]
	\centering
	\includegraphics[width=6in]{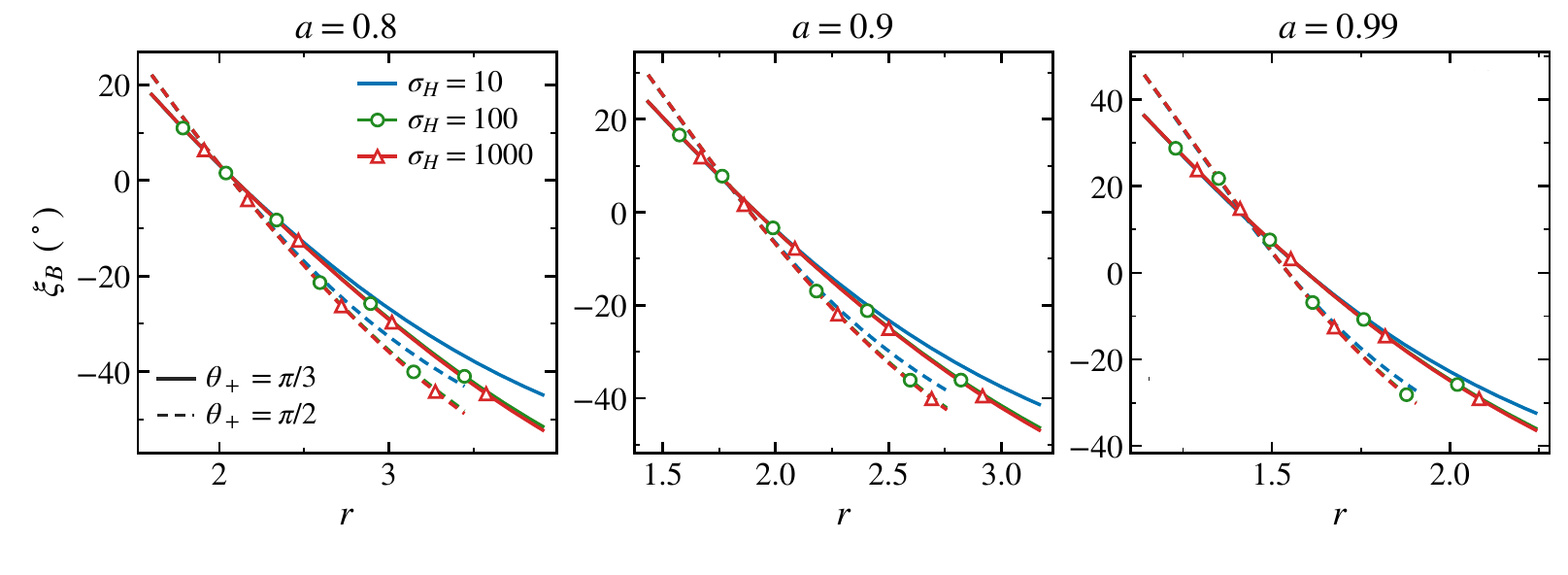}
	\caption{Magnetic-field inclination angle \(\xi_B\) as a function of radial coordinate \(r\) for different black-hole spins and magnetic-surface colatitudes. Solid and dashed lines correspond to \(\theta_+=\pi/3\) and \(\pi/2\), respectively, while blue, green, and red lines correspond to \(\sigma_H=10\), \(100\), and \(1000\). Discrete markers further distinguish the values of \(\sigma_H\).}
	\label{fig:xiB}
\end{figure*}

The comoving magnetic-field orientation also admits a simple near-horizon limit, characterized by the inclination angle \(\xi_B\) defined in Appendix~\ref{app_tetrad}. Substituting the near-horizon expansion of the upstream four-velocity into Eq..~\eqref{eq:xiB} and using \(\omega\to\Omega_H\) as \(r\to r_+\), we obtain
\begin{equation}
	\label{eq:xiBH}
	\tan\xi_{B,H}=
	\frac{2r_+\sin\theta_+}
	{\sqrt{\Sigma_H k_0^{\rm load}}}
	\,(\Omega_H-\Omega_F)\,.
\end{equation}
The dependence on \(A_H\) cancels in the horizon limit. Since both \(\sqrt{k_0^{\rm load}}\) and \(\Omega_F\) are fixed by the adopted plasma-loading and field-line rotation prescriptions, the limiting magnetic-field inclination is independent of mass loading for fixed black-hole spin and magnetic-surface colatitude.

Fig.~\ref{fig:xiB} shows the radial profiles of \(\xi_B\) for different black-hole spins, magnetic-surface colatitudes, and horizon magnetizations. Away from the horizon, the magnetic-field inclination retains a dependence on the mass loading, and increasing either the magnetization or the magnetic-surface colatitude reduces \(\xi_B\) at the same radial coordinate. As the horizon is approached, however, the profiles for different magnetizations converge toward the common limiting value predicted by Eq..~\eqref{eq:xiBH}, confirming the mass-loading independence of the near-horizon magnetic-field orientation in the adopted comoving frame. Furthermore, the profiles for \(\sigma_H=100\) and \(1000\) nearly coincide over the radial range shown, indicating that the magnetic-field orientation also becomes increasingly insensitive to mass loading in the highly magnetized regime. This behavior is consistent with the emergence of the HM solution discussed in Sec.~\ref{sec:weak_loading}.

\subsection{Asymptotic behavior of the pressure correction}
\label{app:pressure_correction}

We examine the pressure contribution to the plasmoid energy in Eq..~\eqref{eq:eps} in both the HM and near-horizon limits. These results motivate the cold-plasmoid approximation adopted in Sec.~\ref{sec:local_reconnection}.

From the reconnection prescription in Eq..~\eqref{eq:vout}, the outflow Lorentz factor satisfies
\begin{equation}
	\gamma_{\rm out}
	=\sqrt{1+\frac{\sigma}{\Lambda}},
	\quad
	\gamma_{\rm out}v_{\rm out}
	=\sqrt{\frac{\sigma}{\Lambda}}.
\end{equation}
Substituting these relations into Eq..~\eqref{eq:eps} and expanding at high magnetization yields
\begin{equation}
	\label{eq:eps_high_sigma}
	\begin{aligned}
		\varepsilon_{(s)}
		={}&
		-\sqrt{\frac{\sigma}{\Lambda}}
		(U_t+s\ell_t)\\
		&-\sqrt{\frac{\Lambda}{\sigma}}
		\left(
		\frac{U_t}{2}
		+\frac{p'}{U^t+s\ell^t}
		\right)
		+\mathcal O\left[
		\left(\frac{\Lambda}{\sigma}\right)^{3/2}
		\right].
	\end{aligned}
\end{equation}
At a fixed exterior reconnection site, the pressure contribution decreases as \(\mathcal O(\sigma^{-1/2})\) provided that the upstream quantities have regular limits, \(U^t+s\ell^t\) remains nonzero, and \(p'\) is bounded. Its relative contribution to the leading-order energy is therefore \(\mathcal O(\sigma^{-1})\) whenever \(U_t+s\ell_t\) has a nonzero limit. Near the zero-energy boundary, however, the leading-order term can be suppressed, and the pressure contribution may become comparable to the finite-magnetization correction.

We next consider the near-horizon limit at fixed finite mass loading. Using Eq..~\eqref{eq:b_covariant}, the unit magnetic four-vector can be written as
\begin{equation}
	\ell^\mu=
	\frac{\zeta^\mu-\sqrt{k_0^{\rm load}}\, U^\mu}{\sqrt D}.
\end{equation}
The temporal component of the plasmoid four-velocity then becomes
\begin{equation}
	u^t_{(s)}
	=
	\gamma_{\rm out}
	\left[
	\left(1-s v_{\rm out} \sqrt{\frac{k_0^{\rm load}}{D}}\right)
	U^t
	+\frac{s v_{\rm out}}{\sqrt D}
	\right].
\end{equation}
Combining this expression with the near-horizon expansion of the upstream four-velocity, we obtain
\begin{equation}
	\label{eq:plasmoid_ut_horizon}
	\begin{aligned}
		u^t_{(s)}
		={}&
		\frac{2r_+A_H\gamma_{{\rm out},H}}
		{\sqrt{\Sigma_H}\Delta}
		\left(
		1-\frac{s v_{{\rm out},H}\sqrt{k_0^{\rm load}}}{\sqrt{D_H}}
		\right)
		+\mathcal O(1).
	\end{aligned}
\end{equation}
Since \(k_{0,H}\leq0\) and \(v_{{\rm out},H}<1\) for finite magnetization, the coefficient of the leading-order term is positive for both ejecta branches. The pressure correction consequently vanishes as \(p'/u^t_{(s)}=\mathcal O(\Delta)\) for bounded \(p'\).

The pressure contribution is thus asymptotically suppressed both at high magnetization and near the horizon. These properties motivate adopting \(p'=0\) as a baseline approximation, although they do not establish that finite-pressure effects are negligible throughout the negative-energy production region. A detailed treatment of the thermodynamic evolution of the reconnection ejecta is beyond the scope of the present work.

\section{Validation of the HM solution}
\label{app:weak_loading_accuracy}

We assess the accuracy of the HM solution derived in Sec.~\ref{sec2} and its application to the semi-analytic reconnection power model. We examine the convergence of the finite-loading GRMHD solutions toward the HM limit and the accuracy of the limiting background at moderate magnetization, particularly near the mass loading that maximizes the reconnection power.

\subsection{Accuracy of the upstream profiles}

\begin{figure*}[htbp]
	\centering
	\includegraphics[width=6in]{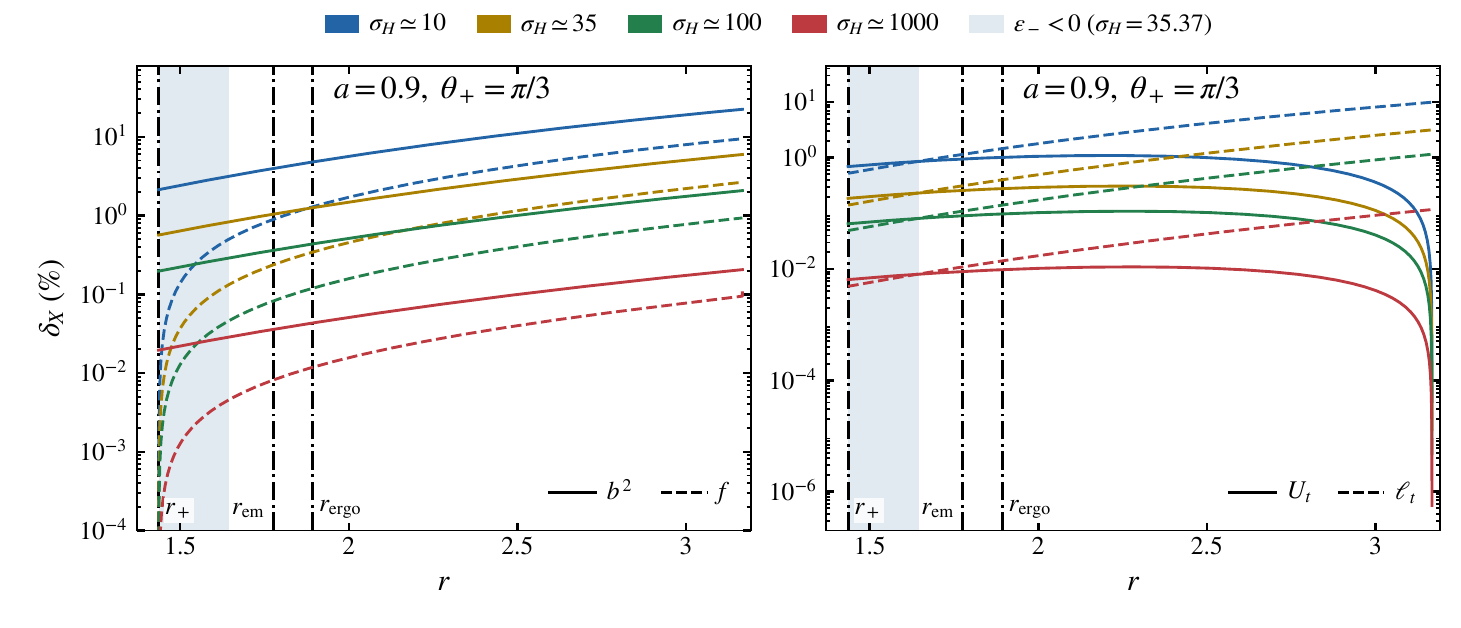}
	\caption{Radial deviations of the finite-loading GRMHD solutions from the HM solution for \(a=0.9\) and \(\theta_+=\pi/3\).
	\textbf{Left:} Relative deviations of the squared comoving magnetic-field strength \(b^2\) (solid lines) and the normalized magnetization \(f=\sigma/\sigma_H\) (dashed lines).
	\textbf{Right:} Relative deviations of the Killing-energy projections \(U_t\) (solid lines) and \(\ell_t\) (dashed lines).
	Different colors distinguish the horizon magnetizations.
	The shaded region indicates the negative-energy production region obtained from the finite-loading solution at the sampled power maximum, \(\sigma_H\simeq 35\).
	The vertical reference lines mark the event horizon \(r_+\), the EM ergosurface \(r_{\rm em}\) of the HM solution, and the spacetime ergosurface \(r_{\rm ergo}\).}
	\label{fig:weak_loading_errors}
\end{figure*}

We first compare the squared comoving magnetic-field strength \(b^2\), the normalized magnetization \(f\), and the Killing-energy projections \(U_t\) and \(\ell_t\) with their corresponding HM profiles. For a quantity \(X\) with a nonvanishing limiting value \(\tilde{X}\), we define the relative deviation as
\begin{equation}
	\label{eq:background_relative_error}
	\delta_X(r;\sigma_H)
	=
	\left|
	\frac{X(r;\sigma_H)}{\tilde{X}(r)}-1
	\right|,
	\quad
	X\in\{b^2,f,U_t,\ell_t\}.
\end{equation}
Of particular relevance to reconnection energetics is the combination \(\mathcal Q_\pm\equiv|\ell_t|\pm U_t\), which determines the leading-order negative energy in the HM limit. Since \(\tilde{\mathcal{Q}}_{+}\) vanishes at the EM ergosurface of the HM solution, its conventional relative deviation becomes ill-conditioned near this boundary. We therefore characterize its accuracy by the normalized absolute deviation
\begin{equation}
	\label{eq:energy_gap_error}
	\delta_{\mathcal Q_+}(r;\sigma_H)=
	\frac{|\mathcal Q_+(r;\sigma_H)-\tilde{\mathcal{Q}}_{+}(r)|}
	{ \tilde{\mathcal{Q}}_-(r)},
\end{equation}
where \( \tilde{\mathcal{Q}}_{\pm}=|\tilde{\ell}_t|\pm \tilde{U}_t\). The denominator provides a characteristic scale for the Killing-energy projections and remains positive in the region of interest.

Fig.~\ref{fig:weak_loading_errors} illustrates the radial deviations for representative inflows with $a=0.9$ and $\theta_+=\pi/3$, including the sampled solution at $\sigma_H=35.37$, close to the refined power maximum at $\sigma_H^*=34.922$ reported in Table~\ref{tab:optimal_loading}.
To distinguish the accuracy of the global inflow structure from that relevant to the reconnection-driven Penrose process, we highlight the radial domain in which negative-energy plasmoids are produced at the sampled power maximum. 
The deviations generally decrease with decreasing mass loading, although their magnitudes vary considerably across the inflow region. In particular, for the quantities relevant to reconnection energetics, the HM approximation is generally more accurate within the negative-energy production region than near the loading surface.

We further quantify this convergence for all six magnetospheric configurations considered in the main text. At \(\sigma_H\simeq 300\), the maximum relative deviations of \(b^2\) and \(f\) over the evaluated radial profiles are approximately \(0.76\%\) and \(0.36\%\), respectively. Most of the relative deviations decrease approximately as \(\sigma_H^{-1}\) with increasing magnetization. Moreover, within the resolved radial domain, we find no evidence of a growing near-horizon discrepancy as the FM point moves inward. These results support regular convergence toward the HM solution.

For all six configurations, at the sampled power maxima, the maximum relative deviations of \(U_t\) and \(\ell_t\) within their respective negative-energy production regions are approximately \(1.03\%\) and \(0.77\%\), respectively. These deviations also bound \(\delta_{\mathcal Q_+}\) at approximately the percent level. By contrast, the relative deviation of \(b^2\) over the entire inflow can reach approximately \(18.7\%\) at these finite magnetizations. Thus, although the accuracy of the HM approximation is not uniform throughout the inflow, the Killing-energy projections remain well approximated in the region most relevant to negative-energy production. This motivates using the analytic background beyond its strictly asymptotic regime.

\subsection{Accuracy of the semi-analytic power model}

We next assess how the deviations in the upstream profiles affect the integrated reconnection power. In the semi-analytic model, the upstream profiles are replaced by their HM counterparts, while the finite-magnetization dependence of the reconnection outflow velocity is retained. Both the full and semi-analytic models adopt the same reconnection-rate and spatial-weighting prescriptions.

\begin{figure*}[htbp]
	\centering
	\includegraphics[width=6in]{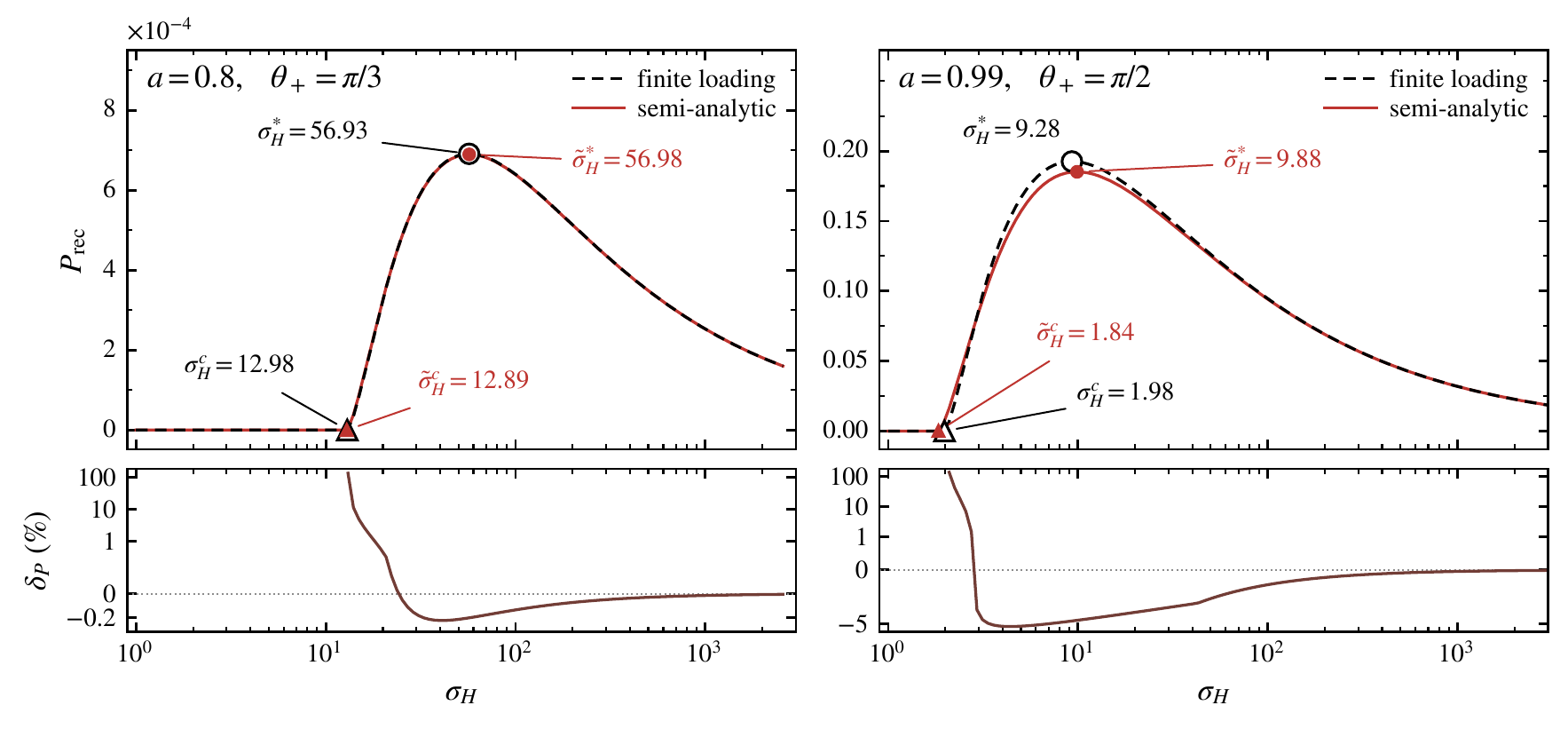}
	\caption{Comparison of the reconnection power obtained from the finite-loading GRMHD solutions with the semi-analytic prediction in Eq..~\eqref{eq:power_semi} for two representative configurations: \(a=0.8,\ \theta_+=\pi/3\) (left) and \(a=0.99,\ \theta_+=\pi/2\) (right). The black dashed and red solid curves denote the full and semi-analytic models, respectively.
	Triangles and circles indicate the independently determined onset thresholds and power maxima, respectively.
	The lower panels show the signed relative power deviation defined in Eq..~\eqref{eq:power_relative_error}.}
	\label{fig:prec_semi}
\end{figure*}

Fig.~\ref{fig:prec_semi} compares the full and semi-analytic power curves for two representative configurations spanning the range of prediction accuracy found in the main text. To quantify their agreement at the same horizon magnetization, we define the signed relative deviation
\begin{equation}
	\label{eq:power_relative_error}
	\delta_P(\sigma_H)=
	\frac{P_{\rm semi}(\sigma_H)}
	{P_{\rm rec}(\sigma_H)}-1,
\end{equation}
which is evaluated only where \(P_{\rm rec}>0\).

Although constructed from the limiting upstream background at vanishing mass loading, the semi-analytic model reproduces both the nonmonotonic power dependence and the location of the power maximum at finite magnetization. For \(a=0.8\) and \(\theta_+=\pi/3\), the predicted optimal magnetization and maximum power differ from the full-model estimates by approximately \(0.1\%\) and \(0.2\%\), respectively. Larger deviations occur for \(a=0.99\) and \(\theta_+=\pi/2\), for which the optimal magnetization is substantially lower. Nevertheless, the deviations in the optimal magnetization and maximum power remain below \(7\%\) and \(4\%\), respectively.

The relative power deviation becomes large near the onset of negative-energy production, where \(P_{\rm rec}\) approaches zero and small differences in the predicted onset thresholds can produce substantial relative discrepancies. These deviations should therefore not be interpreted as comparably large errors in the absolute power. Beyond the onset region, the agreement improves, and the power curves converge toward the same asymptotic behavior as the mass loading decreases.

Together with the comparisons in Sec.~\ref{sec4}, these results show that the HM solution captures the principal features of the mass-loading dependence of reconnection power, including its finite maximum and HM decay. The agreement is obtained without calibrating the limiting background against the power data and supports its use as a predictive approximation to the finite-loading GRMHD solutions.

\section{Geodesic escape in Kerr spacetime}
\label{app:geodesic_escape}

This Appendix records the geodesic equations used to determine whether the positive-energy branch can escape to infinity. Following the ballistic approximation of Sec.~\ref{sec:plasmoid_escape}, the plasmoids are treated as neutral test particles moving on timelike geodesics after leaving the reconnection layer.

For the higher-energy branch, the conserved energy and axial angular momentum per unit rest mass are \(E_g=-u_{t,+}\) and \(L_g=u_{\phi,+}\), respectively. Since the initial polar velocity vanishes for the prescribed radial magnetic surfaces, the Carter constant is
\begin{equation}
	\label{eq:plasmoid_Carter}
	Q_g=\cos^2\theta_+
	\left[
	 a^2(1-E_g^2)
	+\frac{L_g^2}{\sin^2\theta_+}
	\right].
\end{equation}
The radial motion satisfies \(\Sigma^2\dot r^2=R(r)\), where the overdot denotes differentiation with respect to proper time. Introducing the normalized geodesic constants \(\lambda_g=L_g/E_g\) and \(q_g=Q_g/E_g^2\), the radial potential can be written as \cite{Carter:1968rr}
\begin{equation}
	\label{eq:normalized_radial_potential}
	\begin{aligned}
		\frac{R(r)}{E_g^2}
		={}&
		(r^2+a^2-a\lambda_g)^2\\
		&-\Delta
		\left[
		\frac{r^2}{E_g^2}
		+(\lambda_g-a)^2+q_g
		\right].
	\end{aligned}
\end{equation}
As noted in Sec.~\ref{sec:plasmoid_escape}, escape requires \(E_g\geq 1\) and a radially accessible trajectory to infinity, including an exterior turning point whenever the plasmoid is initially directed inward.

The initial radial motion follows directly from the field-sheet structure. Since \(\zeta^r=0\), Eq..~\eqref{eq:b_covariant} gives
\begin{equation}
	\label{eq:plasmoid_radial_velocity}
	u^r_{(s)}=
	\gamma_{\rm out}U^r
	\left(
	1-s v_{\rm out}\sqrt{\frac{k_0^{\rm load}}{D}}
	\right).
\end{equation}
In regions where \(k_0\leq0\), we have \(D\geq k_0^{\rm load}\), and both ejecta are initially directed inward at finite magnetization. Escape from such regions therefore requires a subsequent reversal of the radial motion; the corresponding capture--escape separatrix is the unstable spherical orbit in Eq..~\eqref{eq:spherical_orbit}.

In the HM limit, \(E_g\to\infty\) for the positive-energy branch at any fixed reconnection site with nonzero limiting Killing energy and \(\tilde{f}>0\), so the rest-mass term \(r^2/E_g^2\) in Eq..~\eqref{eq:normalized_radial_potential} vanishes and \(R(r)/E_g^2\) reduces to the null-geodesic potential of Ref.~\cite{Wan:2026aio}.

\bibliographystyle{utphys}
\bibliography{refs}

\end{document}